\documentclass[twocolumn,trackchanges]{aastex701}

\usepackage{amsmath}
\usepackage{amssymb}
\usepackage{lipsum}
\usepackage{xcolor}
\usepackage{upgreek}
\newcommand{\el}[2]{#1\,\textsc{#2}}

\begin{document}

\title{Secular photospheric heating and long-term variability of the post-AGB candidate HD 59509}

\author[0009-0005-6851-7270]{Sh.~T.~Nurmakhametova}
\affiliation{Al-Farabi Kazakh National University, Al-Farabi Ave., 71, 050040, Almaty, Kazakhstan}
\affiliation{Fesenkov Astrophysical Institute, Observatory, 23, Almaty, 050020, Kazakhstan}
\email{shahidanurmahametova@gmail.com}

\author[0000-0002-7449-0108]{N.~L. Vaidman}
\affiliation{Fesenkov Astrophysical Institute, Observatory, 23, Almaty, 050020, Kazakhstan}
\affiliation{Al-Farabi Kazakh National University, Al-Farabi Ave., 71, 050040, Almaty, Kazakhstan}
\email{nva1dmann@gmail.com}

\author[0000-0002-3833-1038]{A.~S. Miroshnichenko}
\affiliation{Fesenkov Astrophysical Institute, Observatory, 23, Almaty, 050020, Kazakhstan}
\affiliation{Department of Physics and Astronomy, University of North Carolina--Greensboro, Greensboro, NC 27402, USA}
\email{a\_mirosh@uncg.edu}

\author[0000-0001-8452-4220]{S.~Danford}
\affiliation{Department of Physics and Astronomy,
University of North Carolina--Greensboro,
Greensboro, NC 27402, USA}
\email{danford@uncg.edu}

\author[0000-0003-2526-2683]{S.~V. Zharikov}
\affiliation{Universidad Nacional Aut\'{o}noma de M\'{e}xico, Instituto de Astronom\'{i}a, AP 106, Ensenada 22800, BC, M\'{e}xico}
\email{zhariaunam@gmail.com}

\author[0000-0002-7981-0916]{V.~G. Klochkova}
\affiliation{Special Astrophysical Observatory of the Russian Academy of Sciences, Nizhnij Arkhyz, Zelenchukskiy Region, Karachai-Cherkessian Republic 369167, Russia}
\email{valentina.r11@ya.ru}

\author[0000-0001-7548-0190]{N. Manset}
\affiliation{Canada-France-Hawaii Telescope Corporation, 65-1238 Mamalahoa Hwy, Kamuela, HI 96743, USA}
\email{manset@cfht.hawaii.edu}

\author[0000-0001-9944-8398]{I.~ V. Reva}
\affiliation{Fesenkov Astrophysical Institute, Observatory, 23, Almaty, 050020, Kazakhstan}
\email{alfekka@gmail.com}

\author[0000-0002-1672-894X]{Ch.~T.~Omarov}
\affiliation{Fesenkov Astrophysical Institute, Observatory, 23, Almaty, 050020, Kazakhstan}
\email{chingis.omarov@gmail.com}

\author[0000-0002-7756-546X]{A.~V.~Kusakin}
\affiliation{Fesenkov Astrophysical Institute, Observatory, 23, Almaty, 050020, Kazakhstan}
\email{kusakin@fai.kz}

\author[0009-0003-0044-3303]{N.~L.~Wasserberg}
\affiliation{North Carolina State University, Raleigh, NC 27695, USA}
\email{noga.wasser@gmail.com}

\author[0000-0001-5163-508X]{S.~A.~Khokhlov}
\affiliation{Fesenkov Astrophysical Institute, Observatory, 23, Almaty, 050020, Kazakhstan}
\affiliation{Al-Farabi Kazakh National University, Al-Farabi Ave., 71, 050040, Almaty, Kazakhstan}
\email{skhokh88@gmail.com}

\author[0000-0001-9788-7485]{A.~ T. Agishev}
\affiliation{Al-Farabi Kazakh National University, Al-Farabi Ave., 71, 050040, Almaty, Kazakhstan}
\affiliation{Fesenkov Astrophysical Institute, Observatory, 23, Almaty, 050020, Kazakhstan}
\email{aldiyar.agishev@gmail.com}

\author[0000-0001-6987-9058]{A.~A.~Khokhlov}
\affiliation{Al-Farabi Kazakh National University, Al-Farabi Ave., 71, 050040, Almaty, Kazakhstan}
\affiliation{Fesenkov Astrophysical Institute, Observatory, 23, Almaty, 050020, Kazakhstan}
\email{kh.azamat92@gmail.com}

\begin{abstract}
We investigate whether the long-term spectral and photometric changes of HD~59509 trace secular photospheric heating associated with post-AGB evolution. We combine approximately two decades of medium- and high-resolution optical \'echelle spectroscopy with multi-decadal optical photometry and archival broadband measurements. Analysis of 71 spectral lines reveals the strengthening of He~I, Si~III, and forbidden [Fe~II] features accompanied by weakening of Si~II, Fe~II circumstellar absorption, and Fe~II emission. Within the observing seasons, Si~II lines strongly correlate with Fe~II circumstellar absorption, indicating a variable circumstellar contribution. The equivalent width ratios of Mg~II/He~I and Si~III/Si~II, calibrated against reference stars, demonstrate a steady increase in the effective temperature from 12.5~kK in 2014 to 15.3~kK in late 2025, yielding a mean heating rate of $146\pm24$~K\,yr$^{-1}$. Long-term optical photometry reveals a secular fading of 0.033~mag\,yr$^{-1}$ since 1990, and the 0.42~mag decline since 2014 is consistent with heating at constant bolometric luminosity. The spectral energy distribution exhibits an infrared (IR) excess produced by circumstellar dust. It shows no hot dust and is of the shell type typical of post-AGB stars with detached dust shells. Under a hydrogen-burning post-AGB interpretation, comparison with evolutionary tracks favors remnant masses of $0.57$--$0.62\,M_\odot$ (with a best-fit value of $0.58\,M_\odot$). The corresponding model luminosities are consistent with the luminosity inferred using the Gaia DR3 distance ($\log L/L_\odot = 3.97^{+0.24}_{-0.20}$). Because the tracks were fitted to the temperatures alone, this agreement directly tests post-AGB evolutionary timescales, and the inferred remnant mass does not depend on the metallicity of the models. These results support secular photospheric heating superposed on a variable and gradually dissipating circumstellar envelope, although the inferred parameters remain sensitive to empirical calibrations and adopted evolutionary models. All spectra analyzed in this work and the complete set of derived measurements are made publicly available.

\end{abstract}


\section{Introduction}

Following the loss of most of their envelopes on the asymptotic giant branch (AGB), low- and intermediate-mass stars contract and evolve towards higher effective temperatures. During the blueward hydrogen-burning phase of post-AGB evolution, the luminosity remains approximately constant, while gas and dust expelled on the AGB form the surrounding circumstellar environment \citep{2003ARA&A..41..391V}.

Multi-epoch spectroscopy has demonstrated that measurable changes in stellar parameters can occur on decadal timescales. In SAO~244567, model-atmosphere analysis revealed changes in effective temperature, surface gravity, and wind properties over less than two decades \citep{2014A&A...565A..40R}. Follow-up ultraviolet spectroscopy showed that the star had since cooled and is now returning towards the AGB, which supports the interpretation that it has experienced a late helium-shell flash \citep{2017MNRAS.464L..51R}. Similarly, the evolution of FG~Sge, another late helium-shell flash object, has been reconstructed over more than a century from its long-term photometric record \citep{1995A&A...294..453V} and from its changing spectrum \citep{2006A&A...459..885J}. Such objects evolve much faster than post-AGB stars in the quiescent hydrogen-burning phase, for which direct evidence of evolution in real time is still scarce. \citet{2022ApJ...939...32H} found changes in the pulsation periods of carbon-rich proto-planetary nebulae with F--G-type central stars over about a decade, consistent with evolutionary models for progenitors of about $1.5$--$2\,M_\odot$. The hot post-AGB star IRAS~18062+2410 (V886~Her) changed its spectral type from A5 to early B within several decades, while its mean brightness declined, which was attributed to heating at constant luminosity \citep{1999AstL...25...25A,2007AstL...33..604A}. Measured temperature histories are particularly valuable because theoretical post-AGB timescales depend on the adopted stellar models and the preceding AGB evolution \citep{2016A&A...588A..25M}.

In this context, HD~59509 (=BD+27$^{\circ}1403$, HIP 36581)  is a particularly interesting object. Historically, spectral type F8 was recorded in the HD catalog based on an objective prism spectrum, while intermediate-band photometry suggested an A2 supergiant classification \citep{1980A&AS...39..205O}. The object was listed as HIP~36581 in the AKARI-based catalog of debris-disk candidates compiled by \citet{2014AJ....148....3L}. Its IR excess provides evidence for circumstellar material, but its evolutionary interpretation requires constraints on the central star. The question addressed here is whether multi-epoch spectroscopy can establish a secular photospheric temperature trend consistent with post-AGB evolution.

Establishing such a trend requires accounting for both photospheric and circumstellar contributions to the absorption spectrum. In B-type spectra, helium lines and the relative strengths of different silicon ions provide temperature diagnostics whose interpretation depends on
atmospheric parameters and the treatment of line formation \citep{2008A&A...478..823M}. Where circumstellar absorption is present, the equivalent width of a line can respond to changes in both the stellar atmosphere and the intervening gas. Therefore, a temperature sequence must be assessed through the consistency of several diagnostics and the accompanying changes in their profiles.

Photometric evolution provides a complementary constraint. At B-star temperatures (10,000--30,000~K), heating at approximately constant bolometric luminosity leads to a declining visual flux as the bolometric correction becomes more negative. Circumstellar extinction can also alter optical brightness, while thermal dust emission contributes to the IR spectral energy distribution \citep{2003ARA&A..41..391V}. Interpreting the photometric changes together with the spectroscopic diagnostics is therefore necessary to assess their relation to secular heating.

We present an analysis of approximately two decades of medium- and high-resolution optical \'{e}chelle spectroscopy of HD~59509, supplemented by multi-decadal optical photometry and archival IR measurements. We examine whether the temperature-sensitive helium and metal lines define a coherent long-term temperature trend, assess the contribution of variable circumstellar absorption, and investigate the relation between the spectral and photometric changes. We then compare the inferred temperature evolution and luminosity with the hydrogen-burning post-AGB evolutionary tracks \citep{2016A&A...588A..25M} to assess the viability of this interpretation and the resulting constraints on the remnant mass. All spectra analyzed in this work and the complete set of derived measurements will be publicly available.

\section{Materials}
\label{sec:materials}

\subsection{Spectroscopic Observations and Data Reduction}

The spectroscopic dataset comprises 59 medium- and high-resolution optical \'{e}chelle spectra obtained between 2002 and 2026. The principal time series consists of 49 spectra collected in 2011--2026 with the 0.81\,m telescope at the Three College Observatory (TCO, North Carolina, USA). The telescope is equipped with a fiber-fed eShel \'{e}chelle spectrograph (Shelyak Instruments) and an ATIK-460EX CCD detector (\(2749\times2199\) pixels, \(4.54~\mu\mathrm{m}\) pixel size). The setup provides a resolving power of \(R\simeq12{,}000\) and continuous wavelength coverage from 3800 to 7900~\AA\ across 31 extracted orders. Wavelength calibration used ThAr comparison-lamp exposures obtained immediately before and after the science exposures. The typical radial-velocity (RV) precision is \(\sim300~\mathrm{m\,s^{-1}}\). The TCO data were reduced using the \textsc{iraf} \'{e}chelle packages \citep{1986SPIE..627..733T,1993ASPC...52..173T}, including bias subtraction, order tracing and extraction, and continuum normalization.

Additional medium-resolution spectra were obtained with the REOSC \'{e}chelle spectrograph on the 2.12\,m telescope at the Observatorio Astron\'{o}mico Nacional de San Pedro M\'{a}rtir (OAN SPM, Mexico), at \(\mathrm{R}\simeq18{,}000\). The spectra taken at McDonald Observatory (McD, Texas, USA) were acquired with the Cassegrain \'{e}chelle spectrograph on the 2.1\,m telescope and the Tull coud\'{e} \'{e}chelle spectrograph \citep{1995PASP..107..251T} on the 2.7\,m Harlan J.~Smith telescope, both at \(\mathrm{R}\simeq60{,}000\). The dataset also includes spectra obtained with the ESPaDOnS spectropolarimeter on the 3.6\,m Canada--France--Hawaii Telescope (CFHT, Maunakea, Hawaii, USA; \(\mathrm{R}\simeq65{,}000\)) and the NES \'{e}chelle spectrograph on the 6.0\,m telescope at the Special Astrophysical Observatory (SAO, Russia; \(\mathrm{R}\simeq60{,}000\)). The observation periods, number of spectra, and wavelength coverage are summarized in Table~\ref{obs}.

The CFHT/ESPaDOnS spectrum was processed with the CFHT \textsc{Upena} pipeline, which uses the \textsc{Libre-ESpRIT} reduction package \citep{1997MNRAS.291..658D}. The processing included optimal extraction, wavelength calibration, and heliocentric correction. Reduction of the SAO/NES spectrum included bias and dark subtraction, flat-field correction, order extraction, and ThAr wavelength calibration, followed by continuum normalization and heliocentric correction.

\subsection{Optical and IR Photometry}

The optical photometry spans 1989--2026 and combines measurements from Hipparcos \citep{1997ESASP1200.....E}, the All Sky Automated Survey (ASAS-3; \citealt{2002AcA....52..397P}), the AAVSO Photometric All-Sky Survey (APASS; \citealt{2015AAS...22533616H}), the All-Sky Automated Survey for Supernovae (ASAS-SN; \citealt{2017PASP..129j4502K}), the Kamogata/Kiso/Kyoto Wide-field Survey (KWS; \citealt{maehara2014kws}), and the Tien-Shan Astronomical Observatory (TShAO).

The TShAO, which belongs to the Fesenkov Astrophysical Institute, is located near Almaty (Kazakhstan). The dataset obtained at TShAO includes \(WBVR\) photoelectric measurements acquired in 2001--2002 with a 0.5\,m telescope and \(V\)-band CCD photometry obtained in 2017--2025 with the 1.0\,m Zeiss-1000 telescope equipped with an Apogee Alta U9000 camera.

The IR time series consists of \(W1\)-band (centered at $\sim$ \(3.4~\mu\mathrm{m}\)) measurements from WISE and NEOWISE \citep{2010AJ....140.1868W,2014ApJ...792...30M}. Together, the optical and IR time series provide the temporal coverage needed to investigate long-term brightness changes.

\begin{deluxetable*}{l l r l c r}
\tabletypesize{\footnotesize}
\tablecaption{Summary of the spectroscopic and photometric datasets used in this work.\label{obs}}
\tablehead{
\colhead{Source} &
\colhead{Dates} &
\colhead{\(N\)} &
\colhead{Telescope / Instrument} &
\colhead{\(R\) / Passband} &
\colhead{Coverage (\AA)}
}
\startdata
\multicolumn{6}{l}{\textit{Spectroscopic observations}} \\
\tableline
TCO     & 2011--2026 & 49 & 0.81\,m / eShel                       & 12\,000 & 3800--7900 \\
OAN SPM & 2013--2019 &  4 & 2.12\,m / REOSC                       & 18\,000 & 3700--7800 \\
McD     & 2002       &  1 & 2.1\,m / Cassegrain \'{e}chelle       & 60\,000 & 5430--6730 \\
McD     & 2005--2012 &  3 & 2.7\,m / Tull coud\'e \'{e}chelle     & 60\,000 & 3700--9000 \\
CFHT    & 2020       &  1 & 3.6\,m / ESPaDOnS                     & 65\,000 & 3700--10500 \\
SAO     & 2020       &  1 & 6.0\,m / NES                          & 60\,000 & 4700--7780 \\
\tableline
\multicolumn{6}{l}{\textit{Photometric observations}} \\
\tableline
Hipparcos     & 1989--1993 &   15 & ESA satellite / Image Dissector Tube          & \(H_p\)       & \nodata \\
TShAO         & 2001--2002 &    2 & 500\,mm / photomultiplier                     & \(WBVR\)      & \nodata \\
ASAS-3        & 2002--2004 &   98 & 200\,mm \(f/2.8\) lens / Apogee AP-10         & \(V\)         & \nodata \\
APASS         & 2012       &    2 & ASA N8 200\,mm \(f/3.6\) / Apogee Alta U16M   & \(B,V\)       & \nodata \\
TShAO         & 2017--2025 &    9 & 1.0\,m Zeiss-1000 / Apogee Alta U9000         & \(B,V,R_{C}\) & \nodata \\
ASAS-SN       & 2019--2025 & 4500 & 14-cm lenses / FLI ProLine PL230              & \(V,g\)       & \nodata \\
KWS           & 2010--2026 & 1979 & 105\,mm lens / SBIG ST-8XME          & \(V\)         & \nodata \\
WISE/NEOWISE  & 2010--2024 & 51 & 40\,cm IR telescope / \(W1\) detector & \(W1\) & \nodata \\
\enddata
\tablecomments{\(N\) denotes the number of spectra or photometric measurements. Wavelength coverage is given for the spectroscopic observations; the photometric passbands are listed in the preceding column.}
\end{deluxetable*}

\subsection{Archival Photometry for the Spectral Energy Distribution}

The archival photometry for the spectral energy distribution (SED) spans the optical to the far-IR. The data were obtained over more than two centuries; their sources, passbands and epochs are listed in Table~\ref{tab:sed_sources}. Because HD~59509 has faded in the optical while its temperature increased, measurements of different epochs are not interchangeable, and the epoch of each data set is indicated in Figure~\ref{fig:sed}.

The earliest data are visual estimates. Lalande recorded the star (Lalande~14571) twice in the 1790s, at 8 and 8.5~mag, and the Bonner Durchmusterung gives 8.1~mag. These estimates refer to visual scales, are uncertain by a few tenths of a magnitude and indicate only the long-term brightness level.

The photoelectric Johnson \(UBV\) photometry of the 1960s ($V=7.95$, $B-V=0.17$, $U-B=0.13$) and the Str\"{o}mgren \(uvby\) photometry of the 1970s ($V=7.94$, $b-y=0.142$, $m_1=0.043$, $c_1=1.175$) describe the optical SED before the fading and were used to normalize the photospheric model. Hipparcos and Tycho observed the star in 1989--1993 ($H_p=7.99$--8.14, $B_T=8.16$, $V_T=8.05$). Later multicolor optical photometry comprises the TShAO $WBVR$ measurements of 2001 December and 2002 January, the APASS $B$, $V$, $r'$ and $i'$ photometry of 2012 January, and the TShAO $B$ and $V$ photometry of 2017--2025. The APASS $g'$ magnitude was not used, because it is $\sim$0.8~mag fainter than expected from $B$ and $V$ of the same night, probably owing to saturation.

In the near-IR, 2MASS observed the star on 1999 December 26 (JD 2451538). The \(K\) and \(L\) photometry was obtained by one of us (A.S.M.) at the NASA 3.0\,m Infrared Telescope Facility (IRTF) on Maunakea on 2000 February 24/25 (JD 2451599), giving $K=7.76$ and $L=7.50$~mag. The mid- and far-IR data are from IRAS (1983), AKARI (2006--2007) and WISE (2010). From IRAS we used the 12 and 60~$\mu$m fluxes and the upper limits at 25 and 100~$\mu$m; from AKARI, the reliable fluxes at 9 and 90~$\mu$m.

This wavelength coverage samples the stellar continuum and the IR emission associated with circumstellar dust. Magnitudes were converted to fluxes with the zero points of the respective photometric systems. The archival measurements were obtained at different epochs and therefore constitute a non-simultaneous SED dataset.

{\catcode`\&=11
\gdef\SEDrefs{(1) \citealt{1880MNRAS..40..437T}; (2) \citealt{1903BD....C......0A}; (3) \citealt{1966AJ.....71..719S}; (4) \citealt{1986A&AS...65..195L}; (5) \citealt{1983A&AS...54...55O}; (6) \citealt{2015A&A...580A..23P}; (7) \citealt{1998A&AS..129..431H}; (8) \citealt{1988iras....1.....B}; (9) \citealt{1990IRASF.C......0M}; (10) \citealt{1997ESASP1200.....E}; (11) \citealt{2006AJ....131.1163S}; (12) \citealt{2020ipac.data.I180A}; (13) \citealt{2010AJ....140.1868W}; (14) \citealt{2019JAVSO..47..130H}; (15) this work.}
}

\begin{deluxetable*}{llll}
\tabletypesize{\footnotesize}
\tablecaption{Archival photometric sources for the SED of HD~59509.\label{tab:sed_sources}}
\tablehead{
\colhead{Source} &
\colhead{Passbands} &
\colhead{Epoch} &
\colhead{Ref.}
}
\startdata
Lalande & visual & 1790s & 1 \\
BD & visual & 1852--1859 & 2 \\
Johnson & \(U,B,V\) & 1960s & 3, 4 \\
Str\"{o}mgren & \(u,v,b,y\) & 1970s & 5, 6, 7 \\
IRAS & \(12, 25, 60, 100~\mu\mathrm{m}\) & 1983 & 8, 9\\
Hipparcos, Tycho& \(H_p, B_T, V_T\) & 1989--1993 & 10 \\
2MASS & \(J,H,K_{\mathrm{s}}\) & 1999 Dec 26 & 11 \\
IRTF & \(K, L\) & 2000 Feb 24/25 & 15 \\
TShAO 0.5\,m & \(W,B,V,R\) & 2001 Dec--2002 Jan & 15 \\
AKARI & \(9, 90~\mu\mathrm{m}\) & 2006--2007 & 12 \\
WISE & \(W1,W2,W3,W4\) & 2010 & 13 \\
APASS DR10 & \(B,V,r',i'\) & 2012 Jan & 14 \\
TShAO 1.0\,m & \(B,V\) & 2017--2025 & 15 \\
\enddata
\tablecomments{The listed passbands describe the spectral coverage of each source catalog. The epochs are those of the observations; $W3$ and $W4$ are from the cryogenic phase of WISE (2010 April). The IRAS fluxes are from the Faint Source Catalog; at 25 and 100~$\mu$m only upper limits are available. The AKARI fluxes at 65 and 160~$\mu$m and the APASS $g'$ magnitude were not used. The IRTF photometry was obtained by A.S.M.}
\tablerefs{\SEDrefs}
\end{deluxetable*}

\section{Methods}
\label{sec:methods}

\subsection{Radial Velocity Measurement Methodology}
\label{subsec:rv_methods}

Radial velocities (RVs) were measured from continuum-normalized spectra at \(R \sim 12{,}000\) using a custom Python cross-correlation code. An empirical median template was used, with its velocity zero point determined from Gaussian fits to metal absorption lines relative to laboratory air wavelengths. Residual wavelength offsets were assessed using the telluric \(\mathrm{O}_2\) B band at 6866.5--6894~\AA\ in the topocentric frame and subtracted from the measured velocities. All reported RVs are heliocentric.

Cross-correlations were computed on a logarithmic wavelength grid with a spacing of \(0.5~\mathrm{km\,s^{-1}}\) over shifts of \(\pm80~\mathrm{km\,s^{-1}}\). The CCF maximum was refined by parabolic interpolation, and measurements with a normalized CCF peak below 0.5 were rejected. The adopted \(\mathrm{RV}_{\mathrm{metal}}\) was the unweighted mean of the accepted metal-line diagnostics, covering \(\mathrm{N\,II}\), \(\mathrm{Si\,II}\), \(\mathrm{Ne\,I}\), \(\mathrm{Si\,III}\), \(\mathrm{S\,II}\), and \(\mathrm{Al\,III}\). Its internal uncertainty was estimated as \(s_v/\sqrt{n}\), where \(s_v\) is the standard deviation of the sample, and \(n\) is the number of measurements entering the mean. The \(\mathrm{He\,I}\) and \(\mathrm{Mg\,II}\) velocities were measured separately and excluded from this mean.

An additional RV series was derived in the 5635--5685~\AA\ interval using a Python implementation of the cross-correlation approach employed by \texttt{XCSAO} \citep{1998PASP..110..934K}. The CFHT spectrum and the empirical median spectrum served as alternative templates. The procedure included logarithmic rebinning, 10\% cosine-bell apodization, and Gaussian fitting of the CCF peak. Formal uncertainties were estimated using the Tonry--Davis relation \citep{1979AJ.....84.1511T}.

\subsection{Emission-Line Profile Measurements}
\label{subsec:balmer_methods}

Telluric absorption \(\mathrm{H}_2\mathrm{O}\) was corrected before measuring the Balmer-line profiles. A single-layer atmospheric transmission model based on HITRAN2020 line data \citep{2022JQSRT.27707949G} was fitted to each spectrum following the approach of \citet{2022A&A...666A.196A}. The water-vapor column, the spectral resolving power, and the velocity shift were free parameters, while the stellar features were masked. Each spectrum was divided by the best-fitting transmission model.

The corrected \(\mathrm{H}\alpha\) and \(\mathrm{H}\beta\) profiles were resampled onto a \(5~\mathrm{km\,s^{-1}}\) velocity grid. A copy smoothed with a Gaussian of \(\sigma=5~\mathrm{km\,s^{-1}}\) was used only to locate the emission peaks and central absorption. The red-peak position was refined by parabolic interpolation. We measured the violet and red peak intensities, \(f_V\) and \(f_R\), in continuum units, the central absorption intensity and velocity, and the peak separation. The violet peak was accepted only when it was a local maximum that exceeded the central absorption by 0.02 in continuum units. Profile asymmetry was quantified by \(V/R=f_V/f_R\). The ratio of peak heights above the continuum, \((f_V-1)/(f_R-1)\), was recorded separately. Equivalent widths were integrated over \(\pm1000~\mathrm{km\,s^{-1}}\) for \(\mathrm{H}\alpha\) and \(\pm600~\mathrm{km\,s^{-1}}\) for \(\mathrm{H}\beta\), with negative values denoting net emission. For \(\mathrm{H}\alpha\), a core EW was also measured between \(-300\) and \(+400~\mathrm{km\,s^{-1}}\).

Emission-wing velocities were measured by matching direct and mirrored profiles \citep{2022AstBu..77..519G}. In our Python implementation, the trial center \(v_{\mathrm c}\) minimized
\begin{equation}
D(v_{\mathrm c})=
\left\langle
\left[f(v)-f(2v_{\mathrm c}-v)\right]^2
\right\rangle_{\Omega},
\end{equation}
where \(f=F/F_{\mathrm c}\) and \(\Omega\) denote the selected profile regions. For \(\mathrm{H}\alpha\), several wing intervals within 120--1000~\(\mathrm{km\,s^{-1}}\) from the trial center were examined. Blends with \(\mathrm{C\,II}\,\lambda\lambda6578,6583\) and \([\mathrm{N\,II}]\,\lambda\lambda6548,6583\) were masked together with their reflected counterparts. The fitting intervals were recentered iteratively, and the minimum of \(D\) was refined by parabolic interpolation. Measurements were made on individual and seasonally averaged profiles. Statistical uncertainties were estimated from 150 Monte Carlo noise realizations using the measured signal-to-noise ratio.

\subsection{Absorption-Line Measurements}
\label{subsec:absorption_methods}

Following the methodology described by \citet{2026ApJ..1008....4V}, the equivalent widths (EWs), the central depths, and the full-widths at half-maximum (FWHMs) were measured for the selected absorption lines. The photospheric and circumstellar features were measured in the frame defined by \(\mathrm{RV}_{\mathrm{metal}}\); forbidden lines and \(\mathrm{Na\,I}\) D were measured using reference velocities of \(+30.5\) and \(+20~\mathrm{km\,s^{-1}}\), respectively. The EWs were obtained by integrating \(1-F/F_{\mathrm c}\) within line-specific windows with half-widths of 75--130~\(\mathrm{km\,s^{-1}}\). The local continuum \(F_{\mathrm c}\) was the median flux in bands extending 10--60~\(\mathrm{km\,s^{-1}}\) beyond the integration limits. The normalized continuum level \(F_{\mathrm c}=1\) was retained when these bands contained cataloged lines or their median differed from unity by more than 5\%. For \(\mathrm{Fe\,II}\) lines, integration was restricted to \(-80\) to \(+30~\mathrm{km\,s^{-1}}\) to reduce contamination from adjacent \(\mathrm{He\,I}\) wings.

Empirical EW uncertainties for \(\mathrm{Si\,II}\,\lambda\lambda6347,6371\) and \(\mathrm{Ne\,I}\,\lambda6402\) were estimated from 300 randomly placed windows of identical width within \(\pm60~\AA\) of each line, excluding cataloged features. The adopted uncertainty was the robust standard deviation, \(1.4826\,\mathrm{MAD}\), where MAD is the median absolute deviation of the resulting EWs from their median.

\subsection{Spectral Energy Distribution Construction}\label{sed_constr}
To evaluate the presence and properties of circumstellar dust, we constructed a broadband spectral energy distribution (SED) of HD~59509 from the photometry listed in Table~\ref{tab:sed_sources}. Magnitudes were converted to fluxes with the zero points of the respective photometric systems, and all fluxes were normalized to the $V$-band flux of 1966, following \citet{2026Galax..14...32N}. Castelli \& Kurucz (ATLAS9, solar metallicity) model spectra were taken from the SVO Theoretical Spectra server. Because the photometry spans several decades of heating, no single photospheric model was fitted: the 9.0~kK model was normalized to the 1966 $V$ flux, and the hotter models were scaled to the same bolometric flux, i.e., to constant luminosity. The far-IR excess was fitted with a modified blackbody, $\lambda F_\lambda\propto\nu^{4+\beta}/[\exp(h\nu/kT_{\rm d})-1]$, with $\beta=0$, 1 and 2.

\subsection{Photometry}

By aggregating optical photometry from Hipparcos, ASAS-3, APASS, TShAO, KWS, and ASAS-SN, we constructed a comprehensive multi-decadal optical light curve.

To ensure a homogeneous photometric scale, special care was devoted to the cross-calibration of the datasets. Although ASAS-SN, TShAO, and KWS operate in close passbands, comparison revealed a systematic discrepancy of 0.1--0.3~mag between ASAS-SN and KWS that varied over time - a behavior characteristic of instrumental saturation rather than color effects. Given that ASAS-SN is known to saturate at $V \approx 10\text{--}11$~mag \citep{2017PASP..129j4502K}, while HD~59509 is 1--2 magnitudes brighter, the KWS photometry was adopted as our primary reference baseline. 

This choice is strongly supported by TShAO CCD measurements, which agree with the KWS within 0.03--0.12~mag (median offset of $\sim 0.05$~mag). To correct the ASAS-SN magnitudes, we matched contemporaneous nights between the measurements in individual ASAS-SN cameras and KWS within a 2-day window (yielding 401 pairs) and fitted a joint model incorporating camera-specific zero-point shifts (ranging from $-0.09$ to $-0.19$~mag) and a time-dependent slope of $+0.026$~mag/yr, reflecting the reduction of saturation effects as the star gradually faded. Following this correction, the residual scatter drops to $0.076$~mag with no remaining seasonal systematics.

To achieve temporal consistency across the entire multi-decadal dataset, observation timestamps from KWS (originally in UT) and WISE (where MJD was rigorously converted via $\mathrm{JD} = \mathrm{MJD} + 2400000.5$) were uniformly transformed into HJD by applying heliocentric corrections (up to $\pm 8$ minutes) matching those already inherent to the remaining photometric sources. 

\subsection{Effective Temperature Estimates}
\label{subsec:temperature_methods}

The effective temperatures were estimated from the EW ratios \(R_{\mathrm{Mg/He}}=W_{\lambda4481}(\mathrm{Mg\,II})/W_{\lambda4471}(\mathrm{He\,I})\) and \(R_{\mathrm{Si}}=W_{\lambda4553}(\mathrm{Si\,III})/W_{\lambda4128}(\mathrm{Si\,II})\). The target and reference spectra were compared at \(R=12{,}000\), using identical measurement windows. Their half-widths were 110, 130, 85, and \(80~\mathrm{km\,s^{-1}}\) for the four lines, respectively. Measurements affected by defective orders or inadequate wavelength coverage were excluded; the silicon ratio was additionally required \(W_{\lambda4128}>0.04~\AA\).

Each ratio was converted to an approximate spectral-subtype coordinate \(s\) using \(\epsilon\)~CMa (B2~II) and HD~184943 (adopted B8 I; \citealt{2024A&A...690A.176N}) as reference stars by \citet{2026ApJ..1010...58V}:
\begin{equation}
s=2+6\,
\frac{\log R-\log R_{\mathrm{B2}}}
     {\log R_{\mathrm{B8}}-\log R_{\mathrm{B2}}},
\end{equation}
where \(s=2\) and 8 correspond to B2 and B8. The reference values for \(R_{\mathrm{Mg/He}}\) were 0.313 and 1.532, and those for \(R_{\mathrm{Si}}\) were 7.22 and 0.18, respectively. The relation was extrapolated outside the reference interval.

Temperatures were assigned by piecewise-linear interpolation, with extrapolation where required, using an adopted set of approximate spectral-subtype--temperature nodes: 18.5~kK (B2), 17.2~kK (B2.5), 16.0~kK (B3), 15.0~kK (B4), 13.8~kK (B5), 13.0~kK (B6), 12.5~kK (B7), 12.0~kK (B8), 10.8~kK (B9), and 9.7~kK (A0). These nodes constitute an approximation used in the analysis rather than a verbatim reproduction of a published calibration guided by published Galactic B-supergiant temperature scales \citep{2006A&A...446..279C,2008A&A...478..823M}, with the B7, B9, and A0 values assigned approximately. Both scales were derived from NLTE, line-blanketed model-atmosphere analyses (with CMFGEN and FASTWIND, respectively), so the nodes correspond to model-atmosphere temperatures of supergiants of the same subtypes. This choice suits HD~59509: a $0.58\,M_\odot$ post-AGB star with $\log L/L_\odot=3.9$--4.0 has $\log g\approx1.6$--1.9 between 12.5 and 15.3~kK, close to the gravities of B supergiants. The model-atmosphere temperatures of the reference stars themselves would not be appropriate; for example, $\epsilon$~CMa has $T_{\mathrm{eff}}=21.75$~kK at $\log g=3.5$ \citep{1998ApJ...498..837A}, about 3~kK above a B2 supergiant. The approximate conversion and different luminosity classes of the reference stars limit the accuracy of absolute temperatures. The two diagnostic series were retained separately. TCO measurements were summarized by seasonal medians for October--September intervals; the 16th--84th percentiles describe within-season variability and exclude calibration systematics.

A supplementary relative scale used the summed EW of \(\mathrm{N\,II}\,\lambda\lambda5667,5676,5680\):
\begin{equation}
\frac{T_{\mathrm{rel}}}{1~\mathrm{kK}}
=18.40+4.79\log_{10}
\left(\frac{W_{\mathrm{N\,II}}}{1~\AA}\right).
\end{equation}
This relation was calibrated against a separately adopted approximate silicon-based temperature scale. Therefore, correlations involving \(\mathrm{N\,II}\) were not treated as independent temperature evidence when this scale was used.

\subsection{Comparison with Post-AGB Evolutionary Tracks}
\label{subsec:track_methods}

To assess the post-AGB interpretation of HD~59509, we compared its inferred temperature evolution with the hydrogen-burning post-AGB sequences of \citet{2016A&A...588A..25M}. The main published grid was supplemented by the sequences in their Table~B.2 to assess the sensitivity to the preceding the AGB evolution. All four metallicities of the main grid ($Z=0.02$, 0.01, 0.001, and 0.0001) and both metallicities of Table~B.2 ($Z=0.01$ and 0.001) were used.Comparisons were restricted to the heating branch at \(3.9<\log_{10}(T_{\mathrm{eff}}/\mathrm{K})<4.6\), using linear interpolation between tabulated model points.

Each sequence was fitted separately, keeping its mass and metallicity fixed and adjusting only the model time \(t_0\) assigned to calendar year 2014.0. For an observation at decimal year \(y_i\), the corresponding model time was \(t_i=t_0+(y_i-2014.0)\,\mathrm{yr}\). The best alignment minimized
\begin{equation}
\chi^2(t_0)=
\sum_i
\left[
\frac{\log_{10}\!\left(T_i/T_{\mathrm{track}}(t_i)\right)}
{\sigma_{\log T}}
\right]^2,
\end{equation}
where \(T_i\) is the inferred temperature and a common comparison scale of \(\sigma_{\log T}=0.02\) dex was adopted. Initial alignments were obtained from individual temperature measurements and refined over \(\pm30\) yr in steps of 0.5 yr. The two line-ratio temperature series were fitted jointly, while the supplementary \(\mathrm{N\,II}\)-based scale was fitted separately. The minimized statistic was used for relative track ranking; the resulting remnant-mass ranges describe the model compatibility conditional on the adopted temperature scale and weights.

As a consistency check, the heating rate from a linear fit to \(T_{\mathrm{eff}}(y)\) was compared with model rates over 12--18 kK. Local model slopes were evaluated within \(\pm0.05\) dex in \(\log_{10}T_{\mathrm{eff}}\). At each metallicity, interpolation of the logarithmic heating rate and luminosity with remnant mass provided the corresponding mass and luminosity estimates. Track luminosities were then compared with luminosities derived from optical photometry, the Gaia-based distance, extinction, and temperature-dependent bolometric corrections. Luminosity was used as a separate consistency constraint in this analysis.

Galactic positions and space velocities were computed with \texttt{astropy} \citep{2022ApJ...935..167A} from the Gaia DR3 proper motion, the distance of Section~\ref{sec:distance}, and a systemic velocity of 30--36~km\,s$^{-1}$, adopting $R_0=8.122$~kpc \citep{2018A&A...615L..15G}. The velocities $(U,V,W)$ refer to the local standard of rest at the position of the star. Orbits were integrated for 3~Gyr in the MWPotential2014 model with \texttt{galpy} \citep{2015ApJS..216...29B}, and the uncertainties of the distance and proper motion were propagated by Monte Carlo sampling. Kinematic membership probabilities were estimated with the criteria of \citet{2014A&A...562A..71B}.

\section{Results}\label{sec:results}

\subsection{Distance}
\label{sec:distance}

The distance to HD~59509 was estimated using the parallax from \textit{Gaia} Data Release~3 (DR3; \citealt{2023A&A...674A...1G}). The catalog value, $\varpi = 0.209 \pm 0.038$~mas, was corrected for the parallax zero-point following \citet{2021A&A...649A...4L}, yielding $\varpi_{\rm corr} = 0.242$~mas. An external uncertainty of $0.075$~mas was adopted following \citet{2022A&A...657A.130M} to account for the underestimated formal errors and systematic uncertainties.

Following the methodology detailed by \citet{2025Univ...11..359V}, we inferred the distance from the corrected parallax using the direction-dependent generalized-gamma prior of \citet{2021AJ....161..147B}. The resulting posterior median, $d = 3.69^{+1.11}_{-0.73}$~kpc, was adopted throughout this work.

At this distance, HD~59509 lies at a Galactocentric radius of 11.5~kpc (10.8--12.5~kpc) and 1.3~kpc (1.1--1.7~kpc) above the Galactic plane. This distance agrees with the geometric distance of 3.87~kpc (3.43--4.38~kpc) of \citet{2021AJ....161..147B}. With the Gaia DR3 proper motion, $(\mu_{\alpha*},\mu_\delta)=(1.270\pm0.034,\,-2.917\pm0.027)$~mas\,yr$^{-1}$, and a systemic velocity of 30--36~km\,s$^{-1}$, its velocity relative to the local standard of rest is $(U,V,W)=(+6\pm10,\,-48^{+11}_{-16},\,+22\pm3)$~km\,s$^{-1}$. The orbit is moderately eccentric ($e=0.18^{+0.07}_{-0.04}$), extends from 8.0 to 11.6~kpc in Galactocentric radius, so that the star is now close to its apocenter, and reaches $z_{\max}=1.6^{+0.5}_{-0.3}$~kpc. The kinematic thick-to-thin disk probability ratio is $TD/D\approx0.1$ (0.04--0.7). The Gaia DR3 renormalized unit weight error is $\mathrm{RUWE}=1.35$.

\subsection{The Optical Spectrum and Its Temporal Evolution}\label{sec:variability}

\begin{figure*}[p]
\centering
\includegraphics[width=\textwidth,height=0.85\textheight,keepaspectratio]{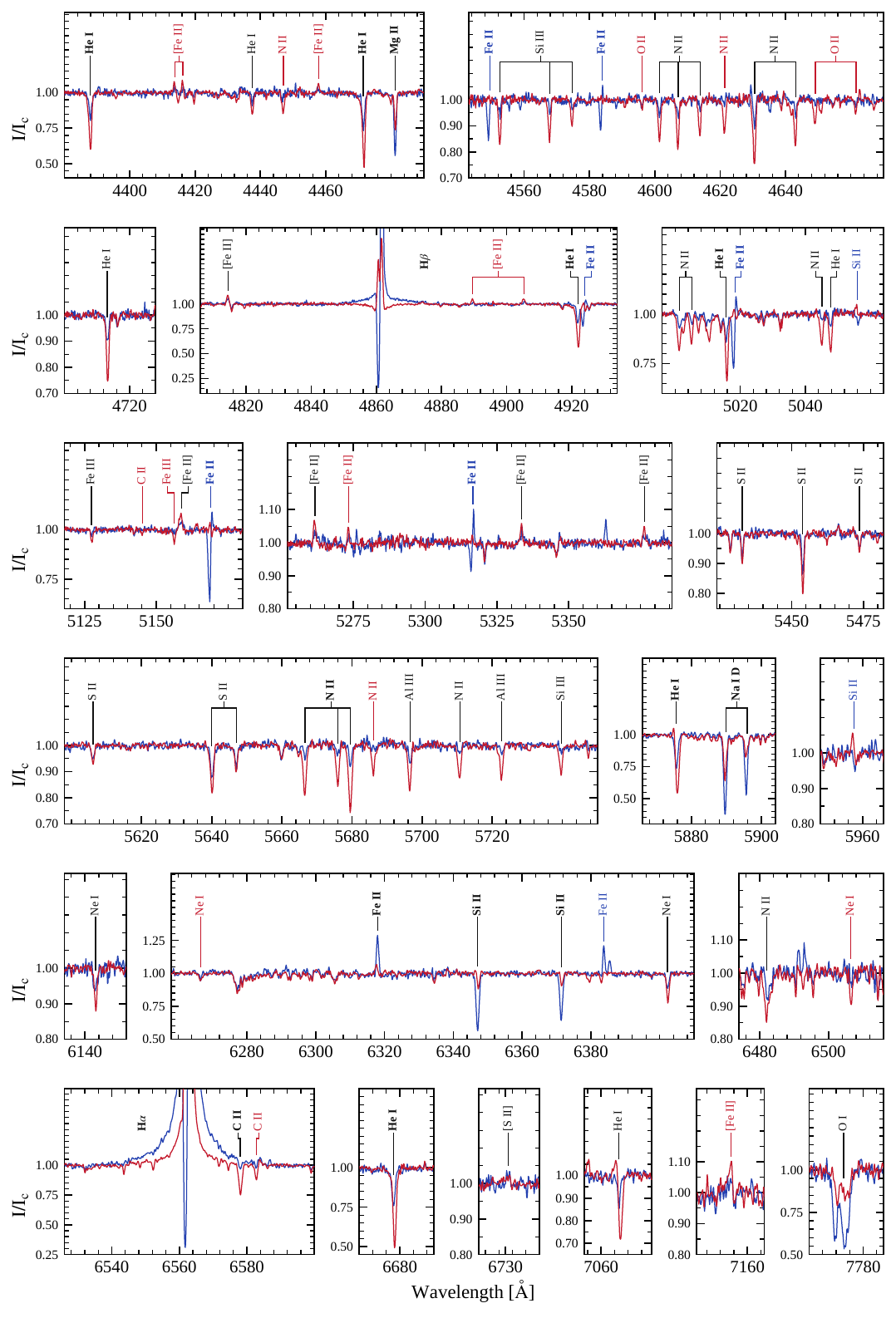}
\caption{Continuum-normalized TCO spectra of HD~59509 obtained on 2013 December 12 (red) and 2024 November 23 (blue), with line identifications.}
\label{fig:iden}
\end{figure*}

Figure~\ref{fig:iden} compares two TCO spectra ($R\approx12\,000$) obtained 11 years apart, on December 12, 2013 and November 23, 2024. At both epochs the spectrum is that of a B-type supergiant with a rich circumstellar component. It shows photospheric lines of He\,\textsc{i}, N\,\textsc{ii}, Si\,\textsc{iii}, O\,\textsc{ii}, Al\,\textsc{iii}, S\,\textsc{ii} and Ne\,\textsc{i}, Si\,\textsc{ii} and Mg\,\textsc{ii} lines with an additional circumstellar component, and H$\alpha$ and H$\beta$ in emission, with a strong redshifted peak and a blueshifted absorption. The Fe\,\textsc{ii} lines combine circumstellar absorption with emission, and forbidden [Fe\,\textsc{ii}] lines stand 3--7\% above the continuum. Together with the IR excess, these features define the B[e] phenomenon \citep{1998A&A...340..117L, 2017ApJ...835...53K, 2020CoSka..50..513M}.

Between the two epochs, the lines of the higher ionization stages (He\,\textsc{i}, N\,\textsc{ii}, Si\,\textsc{iii}, O\,\textsc{ii}, Al\,\textsc{iii}, Ne\,\textsc{i}) strengthened, while Si\,\textsc{ii}, Mg\,\textsc{ii} and the Fe\,\textsc{ii} circumstellar absorption weakened. In 2013 the absorption spectrum is close to that of the B8 reference star HD~184943; by 2024 it has moved most of the way towards $\epsilon$~CMa (B2~II; Figure~\ref{fig:standarts}), although Si\,\textsc{iii}\,$\lambda$4553 is still weaker than Mg\,\textsc{ii}\,$\lambda$4481, i.e., the type is later than B3. The emission weakened at the same time: the H$\alpha$ red peak dropped from $\sim 11.2$ to $\sim 6.0$ in the continuum units.

Over a decade, therefore, the photospheric lines indicate a rising effective temperature, while the circumstellar lines weaken; Sections~\ref{subsec:teff_results} and \ref{subsec:ha_hb_variability} quantify both changes.

\subsection{Classification Indices}\label{subsec:class_indices}

To place HD~59509 between the two comparison stars independently of any temperature calibration, we used two line-strength fractions measured in the same way in all spectra and standards at $R=12\,000$: $\mathrm{EW(N\,II)}/[\mathrm{EW(N\,II)}+\mathrm{EW(S\,II)}]$, with N\,\textsc{ii}\,$\lambda\lambda$5667, 5676, 5680 and S\,\textsc{ii}\,$\lambda\lambda$5640, 5647, and $\mathrm{EW(He\,I)}/[\mathrm{EW(He\,I)}+\mathrm{EW(Mg\,II)}]$, with He\,\textsc{i}\,$\lambda$4471 and Mg\,\textsc{ii}\,$\lambda$4481. Both fractions increase with temperature through the B range. Because the lines of each pair lie within 40\,\AA\ of each other, the indices are insensitive to the continuum placement. In this plane the comparison stars lie at (0.27, 0.41) for HD~184943 (B8) and (0.80, 0.76) for $\epsilon$~CMa (B2~II).

\begin{figure}[ht!]
\centering
\includegraphics[width=\linewidth]{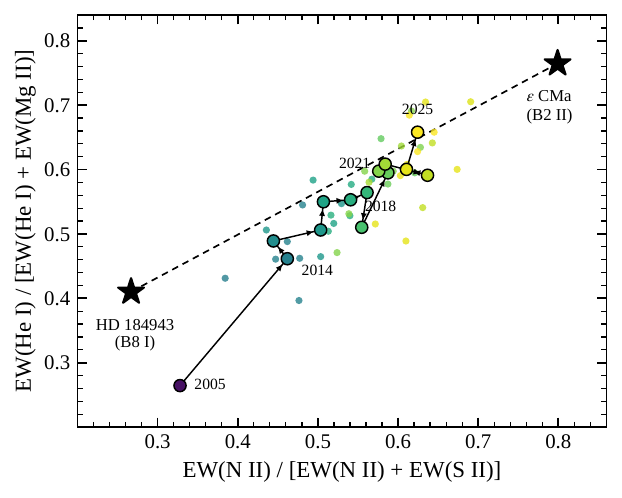}
\caption{Classification plane: $\mathrm{EW(He\,I)}/[\mathrm{EW(He\,I)}+\mathrm{EW(Mg\,II)}]$ against $\mathrm{EW(N\,II)}/[\mathrm{EW(N\,II)}+\mathrm{EW(S\,II)}]$. Small dots: individual spectra of HD~59509; large circles connected in time order: season medians, with selected years labeled. Black stars: the references $\epsilon$~CMa (B2~II) and HD~184943 (B8), joined by the dashed line.}
\label{fig:standarts}
\end{figure}

The season medians of HD~59509 move steadily along the line that joins the two references (Figure~\ref{fig:standarts}). In 2005 the star was at (0.33, 0.26), close to the B8 reference and even below it in the He\,\textsc{i}/Mg\,\textsc{ii} index. It reached (0.46, 0.46) in 2014, (0.54, 0.55) in 2018 and (0.62, 0.66) in late 2025, about two-thirds of the way from HD~184943 to $\epsilon$~CMa. The two indices rise together, although they are based on different elements and ionization stages. The scatter of individual spectra about the season medians is larger for the He\,\textsc{i}/Mg\,\textsc{ii} index (0.04) than for N\,\textsc{ii}/S\,\textsc{ii} (0.03), because Mg\,\textsc{ii}\,$\lambda$4481 contains a variable component (Section~\ref{subsec:si_ne}).

\subsection{Balmer and Iron Lines}
\label{subsec:ha_hb_variability}

\begin{figure}[ht!]
\centering
\includegraphics[width=\linewidth]{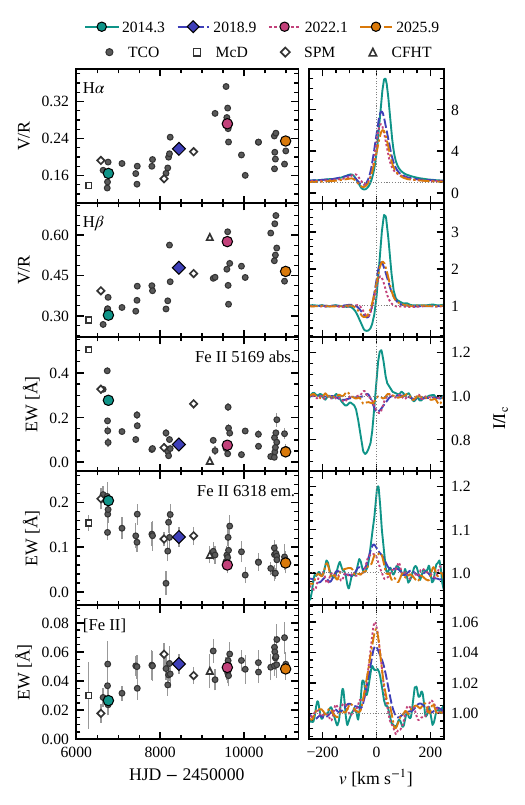}
\caption{Balmer and iron lines of HD~59509. Left, from top: $V/R$ of H$\alpha$ and H$\beta$; equivalent widths of the Fe\,\textsc{ii}\,$\lambda$5169 circumstellar absorption, of the Fe\,\textsc{ii}\,$\lambda$6318 emission and of the mean of seven [Fe\,\textsc{ii}] lines (emission plotted as positive; error bars: empirical uncertainties). Grey symbols: TCO (filled circles), McD (squares), SPM (diamonds), CFHT (triangles). Colored symbols mark four representative spectra, labeled by decimal year: 2014.3, 2018.9, 2022.1 and 2025.9. Right: the profiles of these spectra in the rest frame of the B star, with the same colors and line styles; for [Fe\,\textsc{ii}], relative to the median photospheric velocity, 36.0\,km\,s$^{-1}$.}
\label{fig:ha_hb}
\end{figure}

The H$\alpha$ and H$\beta$ profiles of HD~59509 consist of a strong red emission peak, a blueshifted absorption and a much weaker violet peak (Figure~\ref{fig:ha_hb}). 
%Relative to the photosphere, the H$\alpha$ violet peak, central absorption and red peak lie at $-96\pm15$, $-51\pm11$ and $+22\pm5$~km\,s$^{-1}$, respectively. For H$\beta$, the central absorption and red peak lie at $-42\pm12$ and $+21\pm6$~km\,s$^{-1}$; a violet emission peak is seen in only 8 of 44 spectra, at $-78\pm21$~km\,s$^{-1}$, while in the others the violet side of the profile does not rise above the continuum (means and standard deviations over the spectra; for the H$\beta$ absorption, four outlying values are excluded).

The Balmer emission weakened over the observing span. The season median of the H$\alpha$ red peak decreased from 11.2 continuum units in 2014 to 6.0 in 2025, and that of the H$\beta$ red peak from 3.2 to 1.9. The equivalent width of H$\alpha$ changed from $-17$ to $-22$\,\AA\ in 2013--2014 to $-6$ to $-9$\,\AA\ in 2025. The violet peaks remained nearly constant (1.1--2.3 continuum units for H$\alpha$), so $V/R$ increased mainly because the red peak faded. For H$\alpha$, the season medians of $V/R$ increased from 0.14--0.19 in 2013--2018 to 0.27--0.29 in 2021--2022 and were 0.21 in 2025; for H$\beta$ they increased from 0.28--0.33 to 0.55. $V/R$ is not correlated with the photospheric velocity (Spearman $\rho=-0.07$ for H$\alpha$ and $-0.11$ for H$\beta$).

The iron lines changed in different ways. The circumstellar absorption of Fe\,\textsc{ii}\,$\lambda$5169 was strongest in 2012--2014, with equivalent widths of 0.09--0.50\,\AA. Since 2017 its season medians have been 0.06--0.10\,\AA. The emission of Fe\,\textsc{ii}\,$\lambda$6318 weakened steadily, from a season median of 0.19\,\AA\ in 2014 to 0.06--0.08\,\AA\ in 2023--2025 ($\rho=-0.73$ with time). In contrast, the mean equivalent width of seven [Fe\,\textsc{ii}] lines increased from 0.03\,\AA\ in 2014 to $\sim$ 0.05\,\AA\ in 2016 and has remained at 0.045--0.056\,\AA\ since ($\rho=+0.63$).

\subsection{Line Strengths along the Temperature Sequence}
\label{subsec:ew_teff}

\begin{figure*}[ht!]
\centering
\includegraphics[width=0.92\textwidth]{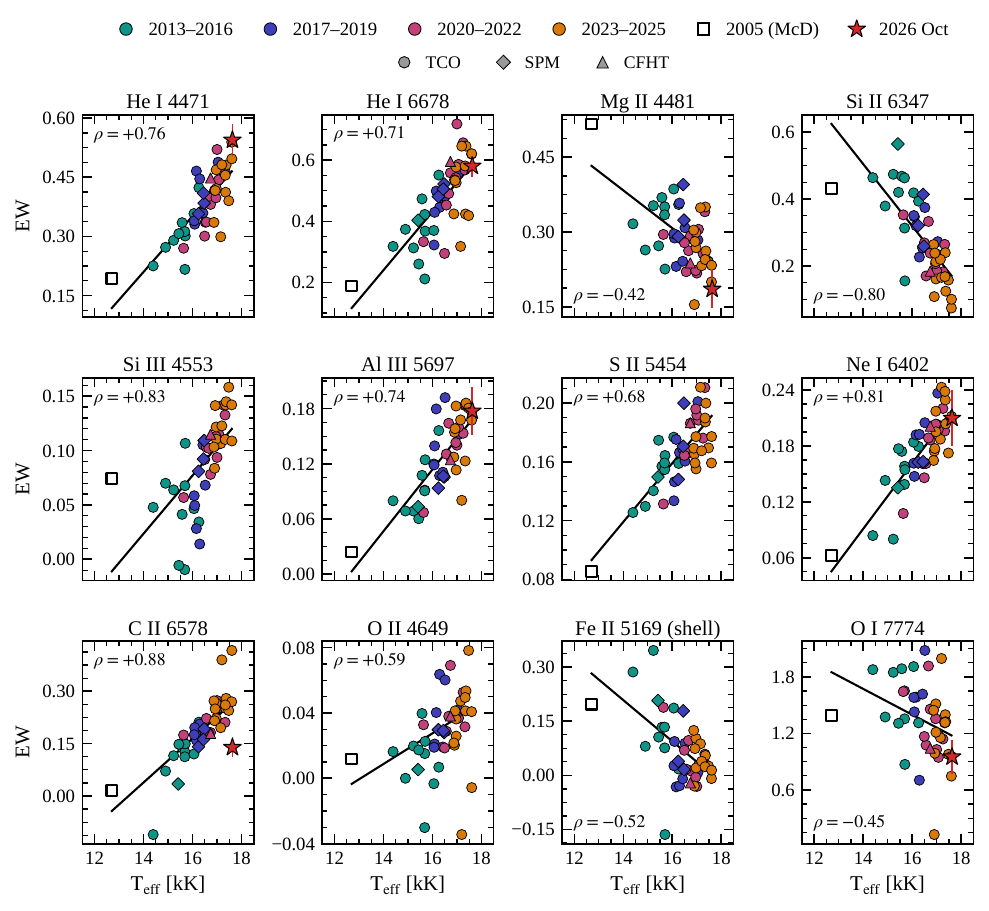}
\caption{Equivalent width (\AA) of twelve representative lines against the relative $T_{\mathrm{eff}}$ (N\,\textsc{ii} scale). Color: epoch group (2013--2016, 2017--2019, 2020--2022, 2023--2025); open square: McD 2005. Symbols: TCO (circles), SPM (diamonds), CFHT (triangles). For Fe\,\textsc{ii}\,$\lambda$5169 only the circumstellar absorption ($-80$ to $+30$\,km\,s$^{-1}$) is integrated. Black lines: linear fits with iterative $4\sigma$ clipping; $\rho$: Spearman coefficient. McD 2012 (defective orders) and TCO 2025 April 18 (anomalous He\,\textsc{i}) are excluded. Red stars: the spectrum of 2026 October 14, shown for seven of the twelve lines and not used in the fits.}
\label{fig:ew}
\end{figure*}

Because a single star with fixed abundances has passed through several spectral subtypes, its spectra can be read like a grid of standards free of star-to-star differences in abundance, gravity and rotation. For each of 71 lines we computed the Spearman coefficient $\rho$ between the equivalent width and the relative \el{N}{ii} temperature, the slope $\mathrm{d}EW/\mathrm{d}T_{\mathrm{eff}}$ and the rms scatter about a linear fit with iterative $4\sigma$ clipping (Figure~\ref{fig:ew}). We excluded the 16 N\,\textsc{ii} lines, which define the scale, and the five [Fe\,\textsc{ii}] lines, which form far from the photosphere. The remaining 50 lines behave coherently:

Nineteen lines strengthen with $T_{\mathrm{eff}}$ at $\rho>0.5$, all of He\,\textsc{i}, C\,\textsc{ii}, O\,\textsc{ii}, Ne\,\textsc{i}, Al\,\textsc{iii}, Si\,\textsc{iii}, S\,\textsc{ii} and Fe\,\textsc{iii}; for example C\,\textsc{ii}\,$\lambda$6578 ($\rho=+0.88$), Ne\,\textsc{i}\,$\lambda$6402 ($+0.81$), He\,\textsc{i}\,$\lambda$4471 and $\lambda$6678 ($+0.76$, $+0.71$), Al\,\textsc{iii}\,$\lambda$5697 ($+0.74$), S\,\textsc{ii}\,$\lambda$5454 ($+0.68$) and O\,\textsc{ii}\,$\lambda$4649 ($+0.59$).

Nine lines weaken at $\rho<-0.5$, all of Si\,\textsc{ii}, Fe\,\textsc{ii} (emission and circumstellar absorption) and Na\,\textsc{i}; for example Si\,\textsc{ii}\,$\lambda$6347 and $\lambda$6371 ($-0.80$, $-0.82$) and the Fe\,\textsc{ii}\,$\lambda$5169 circumstellar absorption ($-0.52$).

None of the 22 weaker correlations ($|\rho|\leq0.5$) has a significant sign opposite to the expected one: Mg\,\textsc{ii}\,$\lambda$4481 ($-0.42$) and O\,\textsc{i}\,$\lambda$7774 ($-0.45$) weaken, and O\,\textsc{ii}\,$\lambda$4596 ($-0.12$, $p=0.4$) is consistent with no change.

The lines are thus ordered by the ionization stage: the higher ions strengthen, the lower ones weaken. The He\,\textsc{i} lines are still strengthening at the hottest epochs. Si\,\textsc{iii}\,$\lambda$4553 ($\rho=+0.83$) follows the same trend, but it is not fully independent of the scale, which was calibrated with the Si\,\textsc{iii}/Si\,\textsc{ii} ratio.

The low-ionization lines scatter more at a given $T_{\mathrm{eff}}$: the rms is 52\,m\AA\ for Mg\,\textsc{ii}\,$\lambda$4481, 65\,m\AA\ for the Fe\,\textsc{ii}\,$\lambda$5169 circumstellar absorption and 0.37\,\AA\ for O\,\textsc{i}\,$\lambda$7774, against 15--31\,m\AA\ for S\,\textsc{ii}\,$\lambda$5454, Ne\,\textsc{i}\,$\lambda$6402, Al\,\textsc{iii}\,$\lambda$5697 and Si\,\textsc{iii}\,$\lambda$4553. These are the lines with a variable circumstellar component (Section~\ref{subsec:si_ne}).

Line-depth ratios of close pairs, which are insensitive to the continuum placement, show the same sequence. Among 16 pairs closer than 60\,\AA, with depths above 0.02 and without N\,\textsc{ii} lines, the ratios Ne\,\textsc{i}\,$\lambda$6402/Si\,\textsc{ii}\,$\lambda$6347 and $\lambda$6371 follow the N\,\textsc{ii} scale most closely ($\rho=0.91$; rms 0.45 and 0.48\,kK), followed by He\,\textsc{i}\,$\lambda$5048/Si\,\textsc{ii}\,$\lambda$5056, Al\,\textsc{iii}\,$\lambda$5697/S\,\textsc{ii}\,$\lambda$5640 and He\,\textsc{i}\,$\lambda$4471/Mg\,\textsc{ii}\,$\lambda$4481 (0.51--0.52\,kK). The pairs with Si\,\textsc{ii} share the caveat noted above; the Al\,\textsc{iii}/S\,\textsc{ii} and He\,\textsc{i}/Mg\,\textsc{ii} pairs are fully independent of calibration.

\subsection{Si\,\textsc{ii} and Ne\,\textsc{i} lines}
\label{subsec:si_ne}

The Si\,\textsc{ii}\,$\lambda\lambda$6347, 6371 and Ne\,\textsc{i}\,$\lambda$6402 lines lie within 55\,\AA\ of each other, away from strong telluric bands, and respond to temperature in opposite directions. The lower level of the Si\,\textsc{ii} lines lies at 8.1\,eV, and the lines weaken as silicon becomes predominantly Si\,\textsc{iii}. The lower level of Ne\,\textsc{i}\,$\lambda$6402 lies at 16.6\,eV, so this line appears only in hot atmospheres and strengthens through the B range. Departures from LTE make the Ne\,\textsc{i} lines of B stars considerably stronger than LTE predicts \citep[see][and references therein]{2000MNRAS.318.1264D}.

Between 2014 and 2025, the TCO season medians of the equivalent width of Si\,\textsc{ii}\,$\lambda$6347 decreased from 0.46 to 0.17--0.19\,\AA\ (Spearman $\rho=-0.68$ with time), and those of Si\,\textsc{ii}\,$\lambda$6371 from 0.34 to 0.13--0.19\,\AA\ ($\rho=-0.70$). Over the same interval Ne\,\textsc{i}\,$\lambda$6402 increased from 0.15 to 0.18--0.24\,\AA\ ($\rho=+0.53$). The depth ratio Ne\,\textsc{i}\,$\lambda$6402/Si\,\textsc{ii}\,$\lambda$6347 rose from 0.38 to 1.1--1.3 ($\rho=+0.78$, $p=2\times10^{-9}$).

Within seasons, after subtracting the season medians, the two elements behave differently. Both Si\,\textsc{ii} lines follow the Fe\,\textsc{ii}\,$\lambda$5169 circumstellar absorption closely ($\rho=+0.77$ and $+0.81$, $p<10^{-8}$) and Mg\,\textsc{ii}\,$\lambda$4481 less tightly ($+0.56$ and $+0.68$). Ne\,\textsc{i}\,$\lambda$6402 follows neither ($\rho=-0.26$ and $+0.14$, $p>0.1$). On 2014 April 10, for example, the Fe\,\textsc{ii}\,$\lambda$5169 circumstellar absorption disappeared and Mg\,\textsc{ii} weakened by a third. The Si\,\textsc{ii} lines dropped to 0.16 and 0.19\,\AA, two to three times ($\lambda$6347) and 1.8 times ($\lambda$6371) below the values of a week before and after, while Ne\,\textsc{i} stayed at 0.15\,\AA. In the spectrum of 2024 November 23, one of the two hottest of the series, the circumstellar absorption was again absent and Si\,\textsc{ii}\,$\lambda$6371 almost vanished (0.01\,\AA).

The profiles show the same difference. In 2013--2016 the Si\,\textsc{ii} lines are broader and have an extended blue wing, whereas Ne\,\textsc{i} remains symmetric about the stellar velocity and deepens with time. Over all epochs, the Si\,\textsc{ii} velocities are on average 6--8\,km\,s$^{-1}$ lower than those of the N\,\textsc{ii} and Ne\,\textsc{i} lines. The equivalent-width ratio of the Si\,\textsc{ii} doublet, $EW(\lambda6347)/EW(\lambda6371)=1.1$--1.3, shows no trend ($\rho=-0.17$). It is well below the ratio of the oscillator strengths, 1.7 ($\log gf=0.149$ and $-0.082$; \citealt{NIST_ASD}). Two low Ne\,\textsc{i} values, 0.08\,\AA\ on December 12, 2013 and March 20, 2024 lie about $3\sigma$ below the neighboring epochs.

\subsection{Photometric Variability}
\label{subsec:phot_var}

\begin{figure*}[ht!]
\centering
\includegraphics[width=\linewidth]{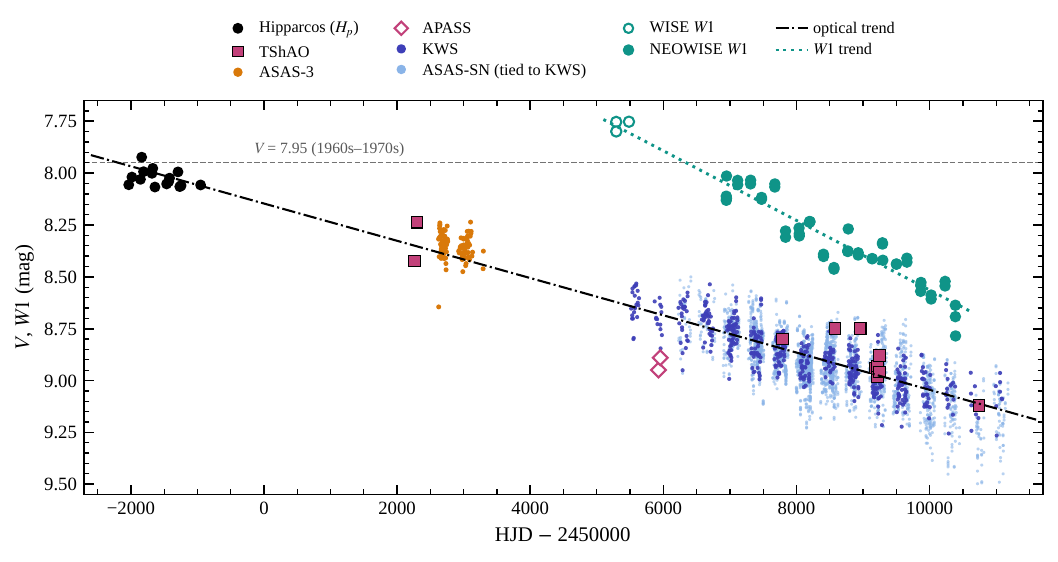}
\caption{Optical and IR light curve of HD~59509. Optical data: Hipparcos ($H_p$), TShAO ($V$; photoelectric photometry of 2001--2002 and CCD photometry of 2017--2025, re-measured on all frames in 2026), ASAS-3, APASS, KWS (dark blue) and ASAS-SN (light blue; tied to the KWS scale). IR data: WISE (open circles) and NEOWISE (filled circles) $W1$. Lines: linear trends of the optical data (dash-dotted) and of $W1$ (dotted). Horizontal dashed line: $V=7.95$\,mag, the mean level of the 1960s--1970s photoelectric photometry \citep{1966AJ.....71..719S,1983A&AS...54...55O}.}
\label{fig:curve}
\end{figure*}

Figure~\ref{fig:curve} combines the optical photometry from Hipparcos, TShAO, ASAS-3, APASS, KWS and ASAS-SN with the WISE/NEOWISE $W1$ measurements. The earliest estimates are close to the level of the 1990s. The BD catalog gives 8.1\,mag, and photoelectric measurements of the 1960s--1970s give $V=7.95$ and 7.94 mag \citep{1966AJ.....71..719S,1983A&AS...54...55O}. The average magnitude measured by Hipparcos is $H_p=8.03$ mag in 1990--1993. 

Afterwards, the star began to fade in the optical range. TShAO gave $V=8.24$ and 8.42 mag in 2001--2002 and ASAS-3 gives a median of 8.35 mag in 2002--2004. KWS gave seasonal medians of $V=8.70$ mag in 2014 and 9.12 mag in 2025. The latter equals to the TShAO value from March 4, 2025. The two APASS data points of 2012 are $\sim 0.2$\,mag fainter than KWS in the same season.

A linear fit to the season medians of all optical data sets of 1990--2026 gives a fading rate of $+0.033$\,mag\,yr$^{-1}$. Fits to shorter intervals give 0.027\,mag\,yr$^{-1}$ for 1990--2004 and 0.037--0.041\,mag\,yr$^{-1}$ after 2004. $W1$ faded faster, at $+0.061$\,mag\,yr$^{-1}$, from 7.75--7.80 in 2010 to 8.6--8.8 in 2024.

The colors became bluer as the star faded. $B-V$ was 0.17 in 1966 \citep{1966AJ.....71..719S}, 0.05--0.09 in 2001--2002, and $-0.03$ to $+0.04$ in 2017--2025 (TShAO). The season medians of the KWS $V-I_c$ color decreased from 0.18 in 2014 to 0.06--0.13 in 2017--2025.

A period search in the KWS photometry revealed no significant periodicity.

\subsection{Spectral Energy Distribution and IR Excess}\label{subsec:sed}

\begin{figure}[ht!]
\centering
\includegraphics[width=1\linewidth]{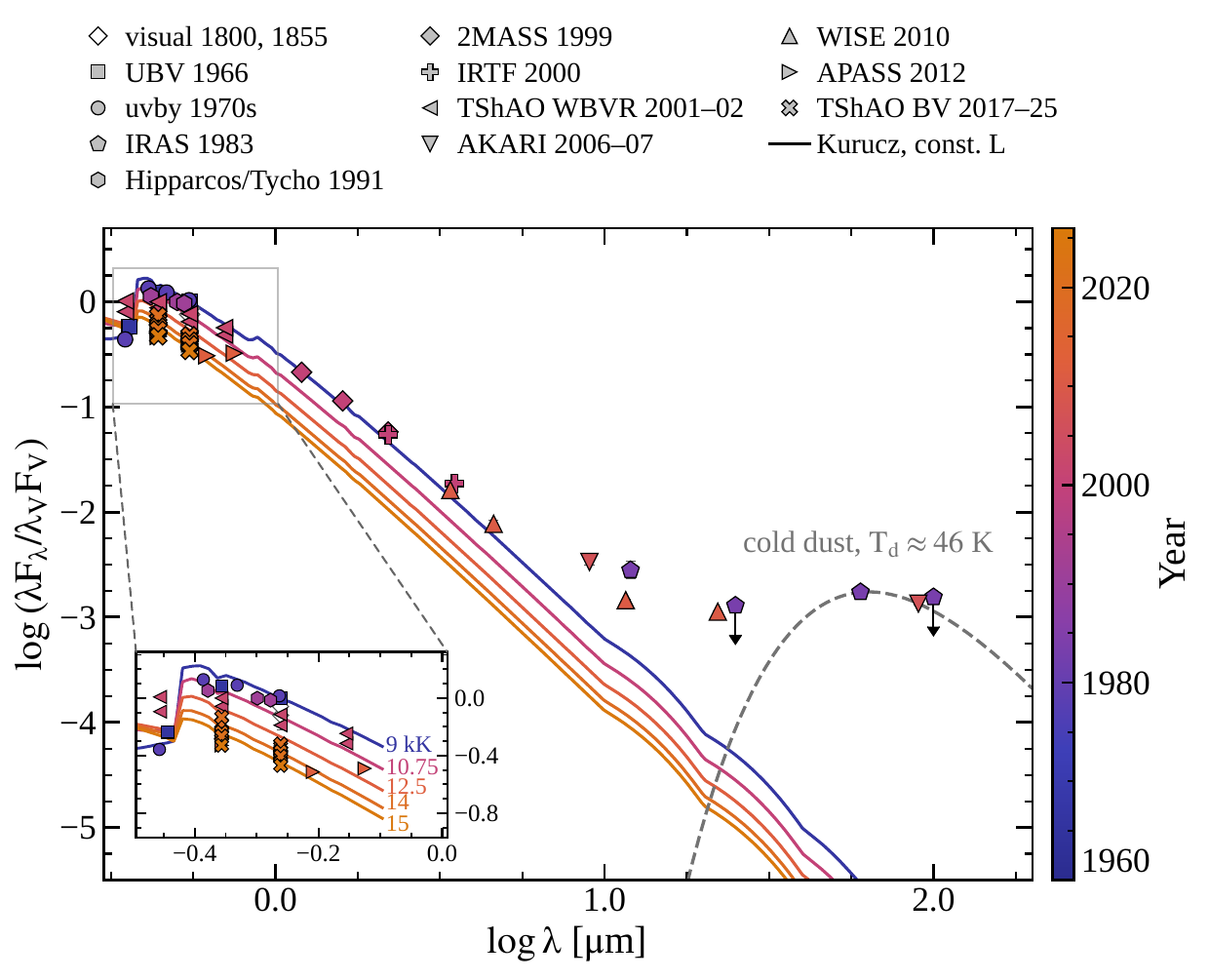}
\caption{Broadband SED of HD~59509, normalized to the $V$-band flux of 1966. Symbol shapes denote the data sets (Table~\ref{tab:sed_sources}) and colors the year of observation; the visual estimates of the 1790s and 1852--1859 are shown as open grey diamonds. Solid lines: Castelli \& Kurucz models for 9.0~kK ($\log g=2.0$) and 10.75, 12.5, 14.0 and 15.0~kK ($\log g=2.5$) at constant bolometric luminosity, normalized so that the 9.0~kK model matches the 1966 $V$ flux; their colors correspond to 1966, 2000, 2012, 2019 and 2025. Dashed grey line: modified blackbody ($\beta=1$, $T_{\rm d}\approx46$~K) fitted to the IRAS 60~$\mu$m and AKARI 90~$\mu$m fluxes. Arrows: IRAS upper limits. Inset: the optical region marked by the grey frame.}
\label{fig:sed}
\end{figure}

Figure~\ref{fig:sed} shows the broadband SED (Section~\ref{sed_constr}), with the epoch of each measurement indicated by color (Table~\ref{tab:sed_sources}). To describe the photosphere, we used Castelli \& Kurucz models \citep{2003IAUS..210P.A20C} for 9.0~kK ($\log g=2.0$) and 10.75, 12.5, 14.0 and 15.0~kK ($\log g=2.5$). The 9.0~kK model was normalized to the $V$ flux of 1966, before the fading began (Section~\ref{subsec:phot_var}); the hotter models were scaled to the same bolometric flux, so that they show the photosphere at constant luminosity at the epochs indicated by their colors. No interstellar extinction was taken into account, as the optical spectrum exhibits no diffuse interstellar bands, which is consistent with the star's high galactic latitude. The bolometric flux of the normalized model, $1.78\times10^{-11}$~W\,m$^{-2}$, corresponds to $\log L/L_\odot=3.88$ at 3.69~kpc, within the range derived from the Gaia distance (Section~\ref{sec:distance}).

The optical photometry follows these models. The measurements of the 1960s--1970s lie on the 9.0~kK model, and the later ones fall progressively below it (Figure~\ref{fig:sed}, inset). At constant luminosity, the 10.75, 12.5, 14.0 and 15.0~kK models predict $V=8.28$, 8.62, 8.90 and 9.07~mag, against the observed $V=8.24$--8.42 in 2001--2002, 8.89--8.95 in 2012 (APASS, $\sim$0.2~mag fainter than KWS in that season), 8.75--8.98 in 2017--2021 and 9.12 in 2025. The fading by 1.2~mag in $V$ since 1966 is thus reproduced by heating from $\approx9$ to $\approx15$~kK at constant luminosity. The TShAO $R$ magnitudes of 2001--2002 lie above the model of their epoch, because this passband includes the H$\alpha$ emission.

In the near-IR, the photosphere of the corresponding epoch lies below the observed fluxes. The 2MASS (1999) and IRTF (2000) fluxes exceed the 10.75~kK model by factors of 1.6, 1.7 and 2.0 in $J$, $H$ and $K$, and by 2.4 in $L$. The WISE $W1$ and $W2$ fluxes (2010) exceed the photosphere of that epoch by factors of 2.9 and 3.3. The near-IR fluxes lie close to the 9.0~kK model only because this excess compensates for the lower near-IR flux of the hotter photosphere. An interstellar reddening of $E(B-V)=0.1$ would reduce these factors by $\approx$25\%.

Although the IR photometry combines data from different epochs, the observed flux exceeds the photospheric one by a factor of $\approx$8--9 at 9--12~$\mu$m, $\approx$45 at 22~$\mu$m and $\sim$10$^3$ at 60--90~$\mu$m, where the photosphere contributes less than 0.2\% of the observed flux. Between the IRAS and WISE epochs the heating changed the photospheric flux at these wavelengths by a factor of $\approx$2, much less than the excess, so the mid- and far-IR excess does not depend on the epochs of the individual measurements. At wavelengths beyond \(\sim\)10~$\mu$m, the emission is dominated by thermal radiation from circumstellar dust grains.

The IR excess rises from 22 to 60~$\mu$m and declines towards 90~$\mu$m (Figure~\ref{fig:sed}). A modified blackbody fitted to the IRAS 60~$\mu$m and AKARI 90~$\mu$m fluxes gives $T_{\rm d}=46$~K (43--49~K) for $\beta=1$, with the dust emission peaking at $\approx$63~$\mu$m in $\lambda F_\lambda$; for $\beta=0$ and 2, $T_{\rm d}=61$ and 37~K, with peaks at 60 and 65~$\mu$m. We therefore adopt $T_{\rm d}\approx35$--60~K. All three fits predict $\approx$0.5~Jy at 100~$\mu$m, consistent with the IRAS upper limit of 0.68~Jy. The cold dust re-emits only $L_{\rm d}/L_*\approx1.5\times10^{-3}$ of the stellar luminosity, so the shell is optically thin. For blackbody grains in radiative equilibrium with a star of $\log L/L_\odot=3.97$, these temperatures correspond to distances of $\approx$2000--5500~au (3600~au for $\beta=1$); small grains, which are hotter at the same distance, would place the dust even farther out. At typical AGB wind velocities of 10--15~km\,s$^{-1}$, this material was lost $\sim$10$^3$~yr ago.

The cold component accounts for at most 10\% of the excess at 22~$\mu$m and for none of the excess at 9--12~$\mu$m, which indicates that warmer dust is also present. The 9--12~$\mu$m fluxes from IRAS (1983) and AKARI (2006--2007) exceed the WISE $W3$ flux (2010) by a factor of $\approx$2, which may reflect different passbands, beam sizes and epochs, and we do not model this warm component. Integrated over 2--100~$\mu$m, the IR excess amounts to $\approx$1\% of the stellar luminosity: about two thirds of it is emitted at 2--5~$\mu$m, $\approx$0.2\% by warm dust at 5--30~$\mu$m and $\approx$0.15\% by the cold dust. An SED with a cold-dust peak near 60~$\mu$m and without near-IR emission from hot dust is characteristic of shell-type post-AGB stars, in which the dust resides in a detached shell expelled on the AGB, as opposed to the disk-type SEDs of post-AGB binaries, whose hot-dust excess starts in the near-IR \citep{2003ARA&A..41..391V,2006A&A...448..641D,2015MNRAS.454.1468K}. HD~59509 therefore belongs to the shell-type post-AGB stars. Its near-IR excess decreases steeply with wavelength ($\lambda F_\lambda\propto\lambda^{-2.3}$ between 2.2 and 4.6~$\mu$m), and $W1$ faded faster (0.061~mag\,yr$^{-1}$) than expected for the photosphere heating at constant luminosity ($\approx$0.03--0.05~mag\,yr$^{-1}$; Section~\ref{subsec:phot_var}); we therefore attribute this excess to free--free and bound--free emission of the ionized envelope, which declined together with H$\alpha$.

\subsection{Temperature History and Comparison with Post-AGB Tracks}
\label{subsec:teff_results}

The two standards-based indicators agree closely: the Spearman coefficient between the $\mathrm{Mg}\,\textsc{ii}/\mathrm{He}\,\textsc{i}$ and $\mathrm{Si}\,\textsc{iii}/\mathrm{Si}\,\textsc{ii}$ ratios is $\rho=-0.83$ for 28 spectra. By the classification criteria of \citet{2015A&A...574A..13E}, $\mathrm{Si}\,\textsc{iii}\,\lambda4553<\mathrm{Mg}\,\textsc{ii}\,\lambda4481$ in all spectra of 2005--2025, the criterion for B3 and later types, and $\mathrm{He}\,\textsc{i}\,\lambda4471>\mathrm{Mg}\,\textsc{ii}\,\lambda4481$ in all season medians since 2015, the criterion for B5 (the two lines are comparable at B8).

\begin{figure}[ht!]
\centering
\includegraphics[width=1\linewidth]{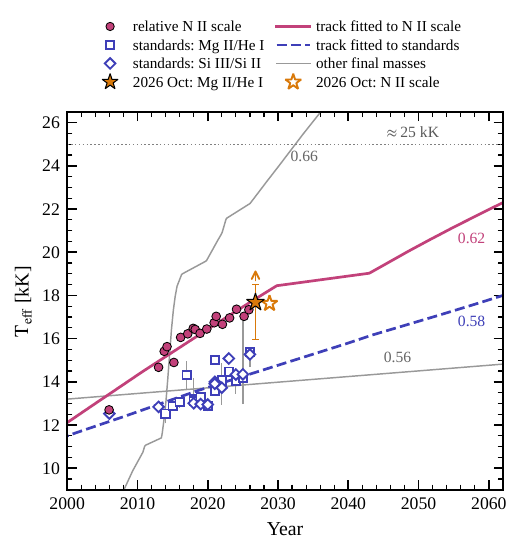}
\caption{Effective temperature of HD~59509 versus time. Filled circles: relative $\mathrm{N}\,\textsc{ii}$ scale (season medians). Open squares and diamonds: standards-based scale from $\mathrm{Mg}\,\textsc{ii}/\mathrm{He}\,\textsc{i}$ and $\mathrm{Si}\,\textsc{iii}/\mathrm{Si}\,\textsc{ii}$ (season medians; bars show the 16--84\% range within a season). Solid and dashed curves: post-AGB tracks of \citet{2016A&A...588A..25M} fitted to the $\mathrm{N}\,\textsc{ii}$ scale ($0.62\,M_{\odot}$) and to the standards-based scale ($0.58\,M_{\odot}$). Grey curves: tracks with final masses of $0.56$ and $0.66\,M_{\odot}$. Orange stars: the spectrum of 2026 October 14, not used in the fits. The filled star is from $\mathrm{Mg}\,\textsc{ii}/\mathrm{He}\,\textsc{i}$; its bar is the error range and the arrow marks extrapolation beyond the B2 node. The open star is the $\mathrm{N}\,\textsc{ii}$ scale, shifted by +2~yr for clarity. Dotted line: 25~kK.}
\label{fig:evol}
\end{figure}

On the standards-based scale, the effective temperature increased from 12.5~kK (B7) in 2014 to 13.0--13.3~kK in late 2017--2019, 13.6--15.1~kK in 2021--2025 and 15.3--15.4~kK (about B4) in late 2025 (Figure~\ref{fig:evol}); the two spectra of early 2017 give 14.3~kK. A linear fit to all 27 season medians of 2005--2025 gives $146\pm24$~K\,yr$^{-1}$ (formal error). The relative $\mathrm{N}\,\textsc{ii}$ scale shows the same trend at a higher level, from 15.6~kK in 2014 to 17.3~kK in the late 2025, with 162~K\,yr$^{-1}$ for 2014--2025 and 217~K\,yr$^{-1}$ for 2005--2025. The two scales agree for the McD spectrum of 2005 (12.5 and 12.7~kK), whereas after 2014 the $\mathrm{N}\,\textsc{ii}$ scale is higher by 1.9--3.5~kK (median 3.0~kK).

The spectrum of October 14, 2026, which is not used in the fits, has the lowest $\mathrm{Mg}\,\textsc{ii}/\mathrm{He}\,\textsc{i}$ ratio of the series, $0.34\pm0.07$. This corresponds to $\approx17.7$~kK, ranging from 15.9~kK to above the B2 node within the errors; the relative $\mathrm{N}\,\textsc{ii}$ scale gives 17.6~kK. In this spectrum $\mathrm{Si}\,\textsc{iii}\,\lambda4553$ is for the first time comparable to $\mathrm{Mg}\,\textsc{ii}\,\lambda4481$ (0.22 and 0.19~\AA). The silicon ratio gives only 13.7~kK, but $\mathrm{Si}\,\textsc{ii}\,\lambda4128$ falls at the noisy blue end of this low-S/N spectrum.

Among the post-AGB sequences of \citet{2016A&A...588A..25M}, the standards-based scale is best fitted by the $0.58\,M_{\odot}$ track ($M_i=2\,M_{\odot}$, $Z=0.02$; $\chi^2=20.7$ for 27 season medians) and equally well by a $0.57\,M_{\odot}$ sequence with a different AGB history ($Z=0.01$, their Table~B.2; $\chi^2=20.4$). Equally good fits ($\Delta\chi^2<1.1$) are obtained at lower metallicities, for $M_i=1.75\,M_\odot$ at $Z=0.001$ ($0.587\,M_\odot$; $\chi^2=21.1$) and for $M_i=1.5\,M_\odot$ at $Z=0.0001$ ($0.602\,M_\odot$; $\chi^2=21.6$). The tracks within $\Delta\chi^2<2$ span $0.57$--{$0.60\,M_{\odot}$ at all metallicities, with $\log L/L_\odot=3.87$--4.00 at 15~kK,} and within $\Delta\chi^2<9$ $0.56$--$0.62\,M_{\odot}$. The steeper relative $\mathrm{N}\,\textsc{ii}$ scale is best fitted by a $0.62\,M_{\odot}$ track ($M_i=2.5\,M_{\odot}$, $Z=0.01$; $\chi^2=4.8$ for 18 season medians). Near 15~kK the tracks heat at 26, 103, 215 and 4335~K\,yr$^{-1}$ for 0.56, 0.58, 0.62 and $0.66\,M_{\odot}$, respectively. The observed rate therefore lies between the 0.58 and $0.62\,M_{\odot}$ values, while the 0.56 and $0.66\,M_{\odot}$ tracks heat about 6 times slower and 30 times faster than observed. The $0.58\,M_{\odot}$ track predicts 14.3~kK for late 2025, against the observed 15.3~kK. At 15~kK the 0.58 and $0.62\,M_{\odot}$ tracks have $\log L/L_{\odot}=3.87$ and 3.97, within the range 3.7--4.3 derived from the Gaia distance (Section~\ref{sec:distance}).

\section{Discussion}\label{sec:discussion}

\subsection{Heating at Constant Luminosity}

Three independent types of evidence describe the same change. The classification lines ratios show heating from 12.5 to 15.3~kK in 2014--2025 (Section~\ref{subsec:teff_results}). Fifty lines of 13 ions, most of which play no role in either temperature scale, strengthen or weaken according to their ionization stage (Figure~\ref{fig:ew}); a veiling continuum or a growing circumstellar contribution would change all lines in the same sense and could not produce this pattern. Finally, the change of the bolometric correction at constant luminosity predicts a fading of 0.43--0.50~mag in $V$ for 2014--2025 \citep{1996ApJ...469..355F,2010AJ....140.1158T}, versus the observed 0.42~mag (Figure~\ref{fig:curve}). The fading therefore requires no additional dust extinction. Indeed, $V-I_c$ became bluer, from 0.18 in 2014 to 0.06--0.13 in 2017--2025, by more than heating alone can explain (at most 0.05~mag), suggesting that the free--free and bound--free emission of the ionized envelope declined together with H$\alpha$. However, part of the line-strength changes is circumstellar. Within a season, the $\mathrm{Si}\,\textsc{ii}$ lines near 6350~\AA\ follow the circumstellar absorption, whereas $\mathrm{Ne}\,\textsc{i}\,\lambda$6402 does not and is the cleaner temperature indicator (Section~\ref{subsec:si_ne}). The two temperature scales differ by about 3~kK after 2014, indicating that the slope of the $\mathrm{N}\,\textsc{ii}$ calibration is too steep. The standards-based scale, tied directly to two observed stars, is the more reliable one, but only a model-atmosphere analysis can fix the absolute temperatures. Its nodes follow model-atmosphere temperatures of B supergiants (Section~\ref{subsec:temperature_methods}), with an estimated uncertainty of $\pm1$--1.5~kK. Shifting all temperatures by $\pm1.5$~kK, or scaling them by $\pm10\%$, moves the best-fitting remnant mass to 0.57 or $0.62\,M_\odot$, within the range given by the two scales, because the fits depend mainly on the relative change.

\subsection{Remnant Mass and Evolutionary Status}

The observed rate, $146\pm24$~K\,yr$^{-1}$, lies between the heating rates of the 0.58 and $0.62\,M_{\odot}$ tracks of \citet{2016A&A...588A..25M} near 15~kK (103 and 215~K\,yr$^{-1}$). The luminosities of these tracks, $\log L/L_{\odot}=3.87$ and 3.97, agree with the value derived from the Gaia distance. This agreement is not trivial because the tracks were fitted to the temperatures alone. The latest points are ahead of the $0.58\,M_{\odot}$ track, which predicts 14.3~kK for late 2025 instead of the observed 15.3~kK, and thus favor masses close to $0.62\,M_{\odot}$. 

This comparison tests the post-AGB timescales directly. Near 15~kK the heating rate of the sequences changes by more than two orders of magnitude between 0.56 and $0.66\,M_\odot$, while their luminosity changes by only 0.3~dex, and the timescales of \citet{2016A&A...588A..25M} are 3--10 times shorter than those of older grids for the same remnant mass. The remnant mass selected by the heating rate alone nevertheless predicts the luminosity derived from the Gaia distance, without adjustment and for any metallicity of the grid (Section~\ref{subsec:teff_results}). It also agrees with the remnants of about $0.58\,M_\odot$ that correspond to the 1.5--$2\,M_\odot$ progenitors favored by the period changes of proto-planetary nebulae \citep{2022ApJ...939...32H}. Those period changes trace the F--G-type part of the post-AGB track, whereas HD~59509 traces the B-type part, so together they test the models at both ends of the crossing.

The luminosity, the height of 1.3~kpc above the Galactic plane, and the heating at constant luminosity on a timescale of decades all point to a post-AGB star. A massive star of similar luminosity would evolve far more slowly, and luminous blue variables are at least an order of magnitude more luminous \citep{1994PASP..106.1025H}; $\log L/L_{\odot}=5$ would require $d\approx12$~kpc, $2.1\sigma$ below the corrected Gaia parallax. We cannot exclude a link with the FS~CMa group \citep{2007ApJ...667..497M}, although secular heating at constant luminosity is not a known property of these stars. Binarity also remains open: the slow change in photospheric velocity, by about 20~km\,s$^{-1}$ between seasons, may be orbital or atmospheric, and the period search revealed no significant periodicity. The Gaia DR3 RUWE of 1.35 is slightly elevated but below the value of 1.4 often used to flag unresolved companions \citep{2021A&A...649A...2L}.

\subsection{The Circumstellar Environment}

The envelope that moves with the B star, traced by the permitted $\mathrm{Fe}\,\textsc{ii}$ emission, the circumstellar absorption, and the inner H$\alpha$ wings, is dissipating. The H$\alpha$ line flux fell three to five times in a decade, and the increase of $V/R$ mainly reflects the fading of the red peak (Section~\ref{subsec:ha_hb_variability}). In contrast, the $[\mathrm{Fe}\,\textsc{ii}]$ lines keep a constant velocity of 30.3~km\,s$^{-1}$ and do not take part in the velocity changes of the photosphere. Their equivalent width rose from $\approx$0.03 to 0.05~\AA\ in 2015--2017, just when the $\mathrm{Fe}\,\textsc{ii}\,\lambda$5169 circumstellar absorption dropped from 0.23 to 0.06~\AA, and has remained nearly constant since. A similar evolution is known in Be stars: after an outburst, a low-density region develops above the star and grows outward, the disk turns into a detached ring, and the permitted metal emission weakens or disappears \citep{2001A&A...379..257R}. In HD~59509, such a thinning of the inner envelope would leave more gas below the critical densities of the forbidden transitions, which would explain why $[\mathrm{Fe}\,\textsc{ii}]$ was strengthened while the permitted emission faded. The static $[\mathrm{Fe}\,\textsc{ii}]$ region may be a detached structure. A compact circumbinary disk of the kind found around many post-AGB binaries, such as HR~4049 \citep{2025Galax..13...26N}, \citep[see also][]{2006A&A...448..641D,2018A&A...620A..85O} is not supported by the SED, which shows no hot dust (Section~\ref{subsec:sed}).

The cold dust (Section~\ref{subsec:sed}) is consistent with a remnant of the AGB wind. The best-fitting sequences of \citet{2016A&A...588A..25M} left the AGB 1.8--2.4~kyr before reaching $\log T_{\mathrm{eff}}=3.85$ and then needed additional time to heat to 15~kK, so gas lost at the end of the AGB at 10--15~km\,s$^{-1}$ would now be at least 3700--7600~au from the star. Blackbody grains reach 35--60~K at 2000--5500~au; small grains, which are hotter at the same distance, reach these temperatures farther out, so the cold dust can reside in this detached shell, while the warmer dust that emits at 9--22~$\mu$m lies closer to the star. Such shell-type SEDs are typical of post-AGB stars without circumbinary disks \citep{2003ARA&A..41..391V,2014MNRAS.439.2211K,2015MNRAS.454.1468K}.

\subsection{Metallicity and Galactic Population}\label{subsec:population}

The metallicity of HD~59509 has not been measured, and our spectra give only an indirect constraint. The $\mathrm{Si}\,\textsc{iii}/\mathrm{Si}\,\textsc{ii}$ ratio does not depend on abundance, while $\mathrm{Mg}\,\textsc{ii}/\mathrm{He}\,\textsc{i}$ scales with Mg/He. In the ten seasons with both ratios the two scales agree to $+0.05\pm0.14$~kK, whereas a Mg deficiency of 0.3~dex relative to the reference stars would raise the $\mathrm{Mg}\,\textsc{ii}/\mathrm{He}\,\textsc{i}$ temperatures by 1.2--3~kK. This argues against a strong $\alpha$-element deficiency, although the circumstellar $\mathrm{Mg}\,\textsc{ii}$ absorption limits the test.

The remnant mass does not depend on the metallicity of the tracks (Section~\ref{subsec:teff_results}), but the progenitor mass does. The equally good fits require $M_i=1.5$--$2.5\,M_\odot$, and the phase lifetimes listed by \citet{2016A&A...588A..25M} give ages of 0.7--1.6~Gyr before the post-AGB phase. Such a young star would belong to the thin disk, whereas HD~59509 lies 1.3~kpc above the plane at a Galactocentric radius of 11.5~kpc (Section~\ref{sec:distance}). At this radius the young thin disk has $[\mathrm{Fe/H}]\approx-0.1$ to $-0.15$ \citep{2014A&A...566A..37G}, i.e. $Z\approx0.01$, and the low-$\alpha$ disk flares, with a scale height about 1.5 times the local value \citep{2016ApJ...823...30B}. To reach $z=1.3$~kpc, a star must cross the plane with $|W|\approx43$~km\,s$^{-1}$, which is $2.7\sigma_W$ for the thin disk and $1.2\sigma_W$ for the thick disk \citep{2014A&A...562A..71B}. The Gaia kinematics favor the thin disk ($TD/D\approx0.1$; Section~\ref{sec:distance}), but the orbit is dynamically warm: it reaches $z_{\max}\approx1.6$~kpc, and the lag of about 48~km\,s$^{-1}$ behind the local circular velocity mainly reflects the eccentricity of an orbit observed near its apocenter. HD~59509 may therefore belong to the flared outer thin disk, although in the tail of its vertical distribution. An older progenitor that gained mass by mass transfer or a merger in a binary, as proposed for the young $\alpha$-rich stars of the thick disk \citep{2015A&A...576L..12C,2015MNRAS.451.2230M,2016A&A...595A..60J}, is not required but cannot be excluded. Because the heating rate constrains the remnant mass rather than the age of the progenitor, such an origin would not change our comparison with the tracks. An abundance analysis giving $[\mathrm{Fe/H}]$ and $[\alpha/\mathrm{Fe}]$ is needed to settle the membership.

\section{Conclusions}\label{sec:conclusion}

We have analyzed 59 \'echelle spectra of HD~59509 obtained in 2002--2026 together with optical photometry taken since 1990 and IR photometry from WISE and NEOWISE. On a temperature scale tied to two reference stars through the $\mathrm{Mg}\,\textsc{ii}/\mathrm{He}\,\textsc{i}$ and $\mathrm{Si}\,\textsc{iii}/\mathrm{Si}\,\textsc{ii}$ EW ratios, the effective temperature increased from 12.5~kK in 2014 to 15.3~kK in late 2025, at $146\pm24$~K\,yr$^{-1}$. Fifty lines of 13 ions respond to this change according to their ionization stage. The $\mathrm{He}\,\textsc{i}$, $\mathrm{Ne}\,\textsc{i}$, $\mathrm{Si}\,\textsc{iii}$ and other lines typical of hotter atmospheres strengthened, while $\mathrm{Si}\,\textsc{ii}$, $\mathrm{Mg}\,\textsc{ii}$ and $\mathrm{Fe}\,\textsc{ii}$ weakened, which excludes veiling as the cause. Between 2014 and 2025 the star faded by 0.42~mag in the $V$--band, as expected from the change of the bolometric correction at constant luminosity, and $V-I_c$ became bluer, so the fading requires no increase in circumstellar extinction.

At the Gaia DR3 distance of 3.69~kpc, HD~59509 has $\log L/L_\odot = 3.97^{+0.24}_{-0.20}$ and lies 1.3~kpc above the Galactic plane. The post-AGB hydrogen-burning tracks reproduce both the heating rate and this luminosity for the remnant masses of $0.57$--$0.62\,M_{\odot}$, with the most recent data favoring the upper end. Because the tracks were fitted to the temperatures alone, this agreement is a direct test of the post-AGB timescales, and it holds for all metallicities of the model grid. The models, however, require progenitors of 1.5--$2.5\,M_\odot$ younger than 2~Gyr, which is unusual 1.3~kpc above the plane. The Gaia DR3 kinematics favor the thin disk, with a dynamically warm orbit that reaches $z_{\max}\approx1.6$~kpc, so HD~59509 may belong to the flared outer thin disk. We therefore consider HD~59509 most likely a post-AGB star caught in directly observable heating, although an FS~CMa-type nature cannot yet be excluded.

The circumstellar envelope that moves with the B star is dissipating. The H$\alpha$ line flux dropped three to five times, the $\mathrm{Fe}\,\textsc{ii}$ emission and circumstellar absorption weakened, and the $V/R$ ratios of the Balmer lines rose mainly because the red peaks faded. The forbidden $[\mathrm{Fe}\,\textsc{ii}]$ lines keep a constant velocity of 30.3~km\,s$^{-1}$, independent of the photospheric velocity, which changes by about 20~km\,s$^{-1}$ between seasons, and they strengthened when the circumstellar absorption collapsed in 2015--2017. The IR excess is of the shell type, without hot dust, and the cold dust is consistent with a detached remnant of the AGB wind. A period search in the velocities, line profiles and photometry revealed no significant periodicity. All spectra and measurements are publicly released. Continued monitoring, a model-atmosphere analysis and chemical abundances will provide the decisive tests of the post-AGB interpretation, and the abundances will also settle the Galactic population of the star.

\section*{Data availability}
The measurements and results derived from this study are available from Zenodo \citep{Vaidman2026zenodo}. % zenodo
The reduced continuum-normalized spectra and their associated metadata are publicly available through the Kazakhstan National Virtual Observatory (KazVO) via the \href{https://vo.fai.kz/obs_data.php}{KazVO spectral service}. % link KazVO

\begin{acknowledgments}
This research was funded by the Science Committee of the Ministry of Science and Higher Education of the Republic of Kazakhstan (Grant No. AP23484898). % projects
The work is carried out within the framework of Program No. BR34836926 "Research and monitoring of near-Earth and deep space through the development and scaling of the Kazakhstan optical telescope network", funded by the Aerospace Committee of the Ministry of Artificial Intelligence and Digital Development of the Republic of Kazakhstan.
This research has made use of the resources, data, and/or
services of the Kazakhstan National Virtual Observatory (KazVO), supported by the Fesenkov Astrophysical Institute and being a member of the IVOA. % KazVO
This research has made use of the SIMBAD database, operated at CDS, Strasbourg, France; SAO/NASA ADS, ASAS, Gaia, data products.
Based on observations obtained at the Canada-France-Hawai\textquoteleft i Telescope (CFHT) which is operated by the National Research Council of Canada, the Institut National des Sciences de l'Univers of the Centre National de la Recherche Scientifique of France, and the University of Hawai\textquoteleft i. CFHT is located on Maunakea on Hawai\textquoteleft i Island, a mountain of considerable cultural, natural, and ecological significance. Maunakea is a sacred site to Native Hawaiians, also known as K\={a}naka \textquoteleft\={O}iwi. Quality observations are made possible by relentless effort of the entire staff at Canada-France-Hawai\textquoteleft i Telescope.
Observations were obtained at the 0.81~m telescope of the Three College Observatory (TCO), San Pedro M\'{a}rtir (SPM), and McDonald Observatories. % others resources 
SVZ acknowledges DGAPA-PAPIIT grant  IN105826.
The authors are grateful to Ms. N. V. Clavell for her support and helpful consultations. % another acknowledgments
\end{acknowledgments}

\software{
astropy \citep{2013A&A...558A..33A,2018AJ....156..123A,2022ApJ...935..167A},
SciPy \citep{2020NatMe..17..261V},
NumPy \citep{2020Natur.585..357H},
matplotlib \citep{2007CSE.....9...90H},
IRAF \citep{1986SPIE..627..733T,1993ASPC...52..173T}
}

\bibliography{ref}{}
\bibliographystyle{aasjournalv7}

\end{document}